%% file: main.tex
\pdfoutput=1
\documentclass[12pt,a4paper]{article}
\usepackage{preprint}
\input{authors.tex}

\newcommand{\PhaseGraphTitle}{PhaseGraph: Unlocking Materials Knowledge from Archival Phase Diagrams through Graph Extraction and Structural Comparison}
\hypersetup{pdftitle={\PhaseGraphTitle},
  pdfauthor={Yuanhao Li; Keyuan Lai; Weixiang Ben; Taiwu Yu; Yiqi Wang; Guangyi Zhang; Shaoliang Chen; Wenwu Zhang; Jiawei Ma; Pengfei Guan}}

\begin{document}
\begin{center}
  {\sffamily\LARGE\bfseries\PhaseGraphTitle\par}
  \vspace{12pt}
  {\small\PhaseGraphAuthors\par}
\end{center}

\begingroup
\small
\noindent\textsuperscript{1}\PhaseGraphAffiliationOne\par
\noindent\textsuperscript{2}\PhaseGraphAffiliationTwo\par
\noindent\textsuperscript{3}\PhaseGraphAffiliationThree\par
\noindent\textsuperscript{4}\PhaseGraphAffiliationFour\par
\noindent\textsuperscript{5}\PhaseGraphAffiliationFive\par
\smallskip
\noindent\PhaseGraphEqualContribution\par
\noindent\PhaseGraphCorrespondence\par
\endgroup

\begin{abstract}
\input{abstract.tex}
\end{abstract}


\input{content.tex}
\FloatBarrier
\bibliographystyle{elsarticle-num}
\bibliography{references}

\clearpage
\part*{Supplementary Information}
\setcounter{section}{0}
\setcounter{figure}{0}
\setcounter{table}{0}
\setcounter{equation}{0}
\renewcommand{\thesection}{\arabic{section}}
\renewcommand{\thefigure}{S\arabic{figure}}
\renewcommand{\thetable}{S\arabic{table}}
\renewcommand{\theequation}{S\arabic{equation}}
\renewcommand{\theHsection}{supp.\arabic{section}}
\renewcommand{\theHfigure}{supp.\arabic{figure}}
\renewcommand{\theHtable}{supp.\arabic{table}}
\renewcommand{\theHequation}{supp.\arabic{equation}}
\begingroup
\captionsetup{font=small,labelfont=bf}
\setlength{\tabcolsep}{6pt}
\setlength{\intextsep}{7pt plus 2pt minus 1pt}
\setstretch{1.0}
\renewcommand{\figurename}{Figure}
\fontsize{10.95pt}{13.6pt}\selectfont
\input{supplementary-content.tex}

\par
\endgroup
\end{document}

%% file: authors.tex
\newcommand{\PhaseGraphAuthors}{Yuanhao Li\textsuperscript{1,\ensuremath{\dagger}}, Keyuan Lai\textsuperscript{1,2,\ensuremath{\dagger}}, Weixiang Ben\textsuperscript{3}, Taiwu Yu\textsuperscript{1}, Yiqi Wang\textsuperscript{1}, Guangyi Zhang\textsuperscript{1}, Shaoliang Chen\textsuperscript{4}, Wenwu Zhang\textsuperscript{1}, Jiawei Ma\textsuperscript{5,*}, Pengfei Guan\textsuperscript{1,*}}
\newcommand{\PhaseGraphAffiliationOne}{Ningbo Institute of Materials Technology and Engineering, Chinese Academy of Sciences, Ningbo, Zhejiang, China}
\newcommand{\PhaseGraphAffiliationTwo}{International Academic Center of Complex Systems, Beijing Normal University, Zhuhai, Guangdong, China}
\newcommand{\PhaseGraphAffiliationThree}{Department of Materials Science and Engineering, University of Toronto, Toronto, Ontario, Canada}
\newcommand{\PhaseGraphAffiliationFour}{China Building Materials Academy, Co., Ltd., Tongzhou, Beijing, China}
\newcommand{\PhaseGraphAffiliationFive}{Department of Computer Science, City University of Hong Kong, Hong Kong, China}
\newcommand{\PhaseGraphEqualContribution}{\textsuperscript{\ensuremath{\dagger}}These authors contributed equally to this work.}
\newcommand{\PhaseGraphCorrespondence}{\textsuperscript{*}Corresponding authors. E-mail: \href{mailto:jiaweima@cityu.edu.hk}{jiaweima@cityu.edu.hk}, \href{mailto:pguan@nimte.ac.cn}{pguan@nimte.ac.cn}}

%% file: abstract.tex
Phase diagrams are fundamental to alloy development, providing essential knowledge of phase stability and transformation pathways across composition and temperature. Yet, despite their central role in materials science, a substantial body of phase-equilibrium knowledge remains embedded in archival images, limiting its accessibility to data-driven materials research. Here, we introduce PhaseGraph, a physics-informed graph framework for the automated extraction, representation, and comparison of binary alloy phase diagrams. By encoding the physical organisation of phase regions in graph construction and validating the extracted structures against controlled geometric benchmarks and expert-labelled references, PhaseGraph transforms phase-diagram images into machine-readable representations that preserve the organisation and relationships of phase regions. Applied to 96 Al- and Ni-based binary phase diagrams, the framework enables quantitative structural comparison and retrieval within alloy collections without requiring explicit phase-name correspondence. Expert validation demonstrates reliable phase-region enumeration, while graph representations quantify connectivity, path-distance distributions, and node heterogeneity to provide a consistent basis for comparing systems of different structural complexity. As a downstream task, graph size is associated with tabulated mixing enthalpy in both collections and distinguishes negative from nonnegative mixing enthalpies, showing that structure recovered from images carries thermodynamic information. Beyond automated image analysis, PhaseGraph unlocks the structural data value of archival phase diagrams, providing reusable inputs for materials discovery and inverse alloy-design workflows.

%% file: content.tex
\section{Introduction}

Phase diagrams encode information about phase stability and transformations, making them fundamental to understanding existing materials and guiding alloy development. In computational materials engineering, they connect thermodynamic descriptions with the design of materials having targeted properties. The CALculation of PHAse Diagrams (CALPHAD) method uses assessed thermodynamic models to calculate phase equilibria and extend knowledge from lower-order systems to multicomponent alloys \cite{Saunders_Miodownik_1998}. Despite advances in computational thermodynamics, substantial experimentally established phase-equilibrium knowledge remains distributed across the literature as graphical phase diagrams.

\begin{methodfigure}\centering
\includegraphics[width=\textwidth]{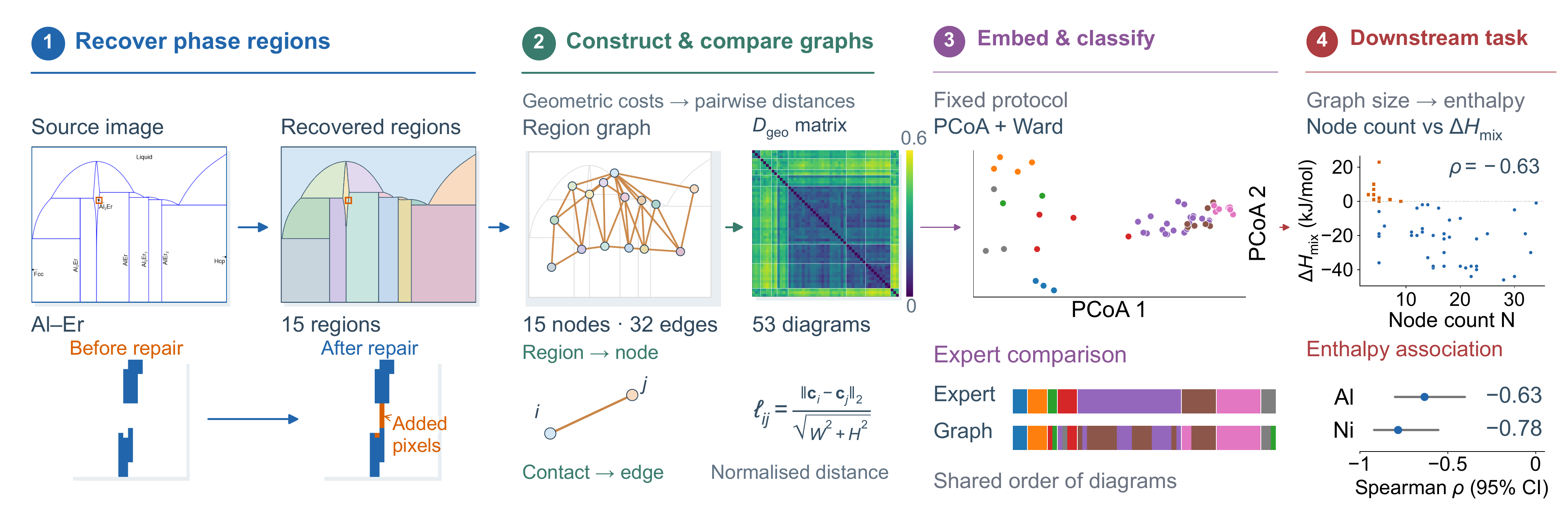}
\caption{Continuous PhaseGraph workflow linking image evidence to structural classification. Step 1 recovers phase regions from a source image using interference-restricted repair; the Al--Er example includes an arrow-occluded neighbourhood marked by orange rectangles. Its before/after insets show the same boundary mask on an identical pixel grid, after dark-interference removal and after local repair, respectively; orange pixels identify the restored connection. Step 2 carries field colours into nodes at internal representative points, assigns geometric costs to contacts and compares the resulting graphs using $D_{\mathrm{geo}}$. Step 3 embeds the distance matrix and obtains an unsupervised partition, followed by comparison with expert groups. The matrix, PCoA--Ward map and two membership strips use the same 53-diagram Al collection; the matrix and membership strips follow the same expert-class ordering, while the two strips compare expert and display-aligned graph assignments. Colour alignment to expert labels is applied only after clustering, for display. Phase names are not required. The method is evaluated on all 96 Al- and Ni-based diagrams. Step 4 is a downstream use of the graphs: node count is related to the tabulated mixing enthalpy of the element pair (Al-based scatter shown). The points and horizontal intervals below it summarise Spearman correlations and their 95\% bootstrap intervals for Al and Ni; full results are in Fig.~\ref{fig:complexity}.}
\label{fig:workflow}\end{methodfigure}
\methodfigurebarrier

Machine learning has been increasingly used to support materials-property prediction, including machine-readable chemical representations and physical behavior in complex material environments \cite{li2025element2vecbuildchemicalelement,tu2026active,li2026fluid,feng2026machine}. Data-driven techniques have also been introduced into phase diagram prediction \cite{phase_ml}. Deffrennes and colleagues combined elemental thermodynamic properties with CALPHAD-derived descriptors to predict the number of coexisting phases in ternary isothermal sections \cite{phase_classify}. Their random-forest model achieved an average accuracy of 84\% across ten 800~K sections of the Al--Cu--Mg--Si--Zn system. Predicting equilibria and recovering information from existing diagrams address complementary needs. Archival images contain both numerical boundaries and structural relationships, including which phase regions touch and how those contacts are arranged. Reusing these relationships requires a representation that accommodates different region counts and remains usable when phase names cannot be recognised reliably.

Automated phase-diagram analysis has addressed contours, labels and critical points\cite{automated_phase_analysis}, including applications to metallic glass-forming ability \cite{phase_extract}. Graph descriptions of phase-equilibrium topology also predate this work, including ternary cross-section triangulation \cite{phase_graph_history}. More broadly, materials databases and descriptor libraries facilitate reuse of structured scientific information \cite{materials_project,materials_features,matminer}, while ChemDataExtractor and related literature-mining methods recover chemical properties and synthesis information from documents \cite{chemdata,dd_extraction,dd_tetrahedron}. ImageDataExtractor, MolScribe and image-based reticular chemistry mining demonstrate the conversion of scientific images into quantitative objects \cite{imagedata,molscribe,dd_image}. For phase diagrams, the remaining task is to connect image-derived region structure to a reproducible comparison across alloy systems.

Graph representations describe phase regions as nodes and their shared boundaries as edges. Region adjacency graphs provide an established description of image partitions \cite{region_graph}, with morphology, contour analysis and graph-based segmentation supplying construction operators \cite{morphology,contours,normalized_cuts,graph_segmentation}. Topological skeletons have also been used to denoise scientific diagrams \cite{diagram_topology}. Reliable construction remains essential: a short interruption can merge neighbouring regions, while unrestricted closing can remove a genuine narrow region. These errors change the graph even when most boundary pixels are recovered. Physical region and contact conventions must therefore guide extraction, and validation must assess the partition produced by repair.

Graph dissimilarities compare graphs of unequal size without requiring corresponding node identities \cite{graph_metrics,network_dynamics}. Dissimilarity combines path distributions, node dispersion and centrality \cite{d_measure} while graph portrait divergence provides another information-theoretic description \cite{portrait}. Retaining relative node positions can distinguish diagrams with identical contacts but different spatial arrangements. Graph dissimilarity measures have also been used to characterize and discovery of materials \cite{ouyang2025graph, schwalbe2019graph}. Representation and projection controls are needed to establish how this information contributes to structural comparison and how much of the apparent grouping depends on a low-dimensional display.

Here, we introduce PhaseGraph, a physics-informed graph framework for automated extraction, representation and comparison of binary alloy phase diagrams. Phase-region and shared-boundary conventions guide construction of graphs that retain both adjacency and relative geometry. We evaluate region recovery, structural comparison and expert-class concordance using 96 Al- and Ni-based diagrams, controlled benchmarks and expert references, and relate graph size to tabulated mixing enthalpy as a downstream task \cite{takeuchi2010mixing,meng2025negative,chen2023map}. The resulting graphs support comparison and retrieval within alloy collections without explicit phase-name correspondence. PhaseGraph makes archival structural information machine-readable and reusable in computational materials investigations, providing a foundation for future multicomponent alloy-development workflows.

\section{The PhaseGraph workflow}

The PhaseGraph workflow consists of four steps (Figure 1): (1) recover phase regions from source images, (2) construct and compare region graphs, (3) embed and classify the resulting distance matrix, and (4) relate graph structure to an independent thermodynamic quantity in a downstream analysis. Steps 1--3 enable structural comparison of phase diagrams and evaluation against expert-defined groups without requiring phase-name recognition; Step 4 tests whether the recovered structure carries thermodynamic information. We use binary systems of Al and Ni as the principal representative collections. These two elements are the base metals of major structural alloy families, namely aluminium alloys and nickel-based superalloys, so their binary systems with other elements are among the best characterised within the CALPHAD framework \cite{Saunders_Miodownik_1998}. Al forms binaries ranging from simple eutectic systems with limited solubility to intermetallic-rich ones. Ni retains its face-centred cubic structure up to melting and forms ordered phases and extensive solid solutions with neighbouring transition metals.

\subsection{Step 1: Recover phase regions from image evidence}

The physical basis of the representation is the partition of a composition--temperature section into phase regions and the contacts defined by their boundaries. PhaseGraph encodes this organisation through one node per connected region and an edge for a shared boundary. Restricting repair to interference neighbourhoods preserves the distinction between an interrupted boundary and a genuinely narrow region. Here, physics-informed construction refers to these phase-region and contact conventions; quantitative thermodynamic information remains associated with the source diagram. This definition connects the image operations to the physical object represented by the graph.

The evaluation collection contains 53 Al-based and 43 Ni-based binary diagrams from CompuTherm \cite{computherm}. Their common source-canvas width is 1024 pixels. Each source image retains its system identifier and hash. The extractor operates on planar partitions with sparse coloured boundaries on light backgrounds. An optional width-normalisation step restores the reference pixel scale before the geometric operators are applied. In HSV space, blue and red traces supply candidate phase-boundary evidence. Dark components that intersect those traces identify interference neighbourhoods. Directional closing is restricted to these neighbourhoods after affected pixels are cleared, protecting unrelated narrow fields. Thinning \cite{thinning}, one-pixel dilation and an outer wall yield the partition mask; interior components of at least 20 pixels become fields. OCR is excluded from field and adjacency decisions. Figure~\ref{fig:workflow} links the source image to these intermediate objects. Frame detection, colour ranges and every pixel-scale parameter are specified in the Supplementary Information (SI).

A separate region-enumeration reference contains 18 diagrams, nine from each collection, and 275 interior anchors. Ten experts independently checked the enumeration and agreed. The classification reference evaluates visual grouping, while the enumeration reference evaluates region counts and anchor correspondence.

\subsection{Step 2: Construct and compare weighted region graphs}

Each connected region in the partition mask becomes a node of a simple undirected graph $G=(V,E)$. Probes across partition walls establish contacts with at least three supporting wall pixels. Isolated nodes are retained. Each contact receives the geometric edge cost
\begin{equation}
\ell_{ij}=\frac{\lVert\mathbf c_i-\mathbf c_j\rVert_2}
{\sqrt{W_{\mathrm p}^2+H_{\mathrm p}^2}},
\label{eq:edge}
\end{equation}
where $\mathbf c_i$ and $\mathbf c_j$ are the internal representative points of contacting regions $i$ and $j$ in pixel coordinates. The algorithm uses the rounded centroid when it falls inside the region and otherwise selects a nearby interior point using the rule given in the SI. The denominator is the diagonal of the plot interior, with pixel width $W_{\mathrm p}$ and height $H_{\mathrm p}$. Shared-boundary pixel counts are recorded as contact attributes.

We adapt the distribution-based D-measure of Schieber et al.\cite{d_measure} to compare geometrically weighted phase-region graphs. The geometric dissimilarity is
\begin{equation}
\begin{aligned}
D_{\mathrm{geo}}(G,G')={}&w_1\sqrt{J(\mu_G,\mu_{G'})}\\
 &+w_2\left|\sqrt{\operatorname{NND}(G)}-\sqrt{\operatorname{NND}(G')}\right|\\
 &+w_3\sqrt{J(\widetilde{\mathbf x}_G,\widetilde{\mathbf x}_{G'})},
\end{aligned}
\label{eq:distance}
\end{equation}
where $G$ and $G'$ denote the two phase-region graphs being compared. The distribution $\mu_G$ summarises the weighted shortest-path distances in $G$, $\operatorname{NND}(G)$ is the network node dispersion in equation~(\ref{eq:nnd}), and $\widetilde{\mathbf x}_G$ is the normalised, sorted and zero-padded alpha-centrality vector. The corresponding quantities for $G'$ are defined in the same way. The weights satisfy $w_1+w_2+w_3=1$. We use $(w_1,w_2,w_3)=(0.45,0.45,0.10)$ following Schieber et al.\cite{d_measure} Their centrality term averages contributions from the graphs and their complements. Here $w_3$ weights the centrality comparison of the two weighted region graphs. The function $J$ is the normalised Jensen--Shannon divergence in equation~(\ref{eq:js}).

The normalised Jensen--Shannon divergence\cite{js_divergence} is
\begin{equation}
J(\mathbf p,\mathbf q)=
\frac{S((\mathbf p+\mathbf q)/2)-[S(\mathbf p)+S(\mathbf q)]/2}{\ln 2},
\label{eq:js}
\end{equation}
where $\mathbf p$ and $\mathbf q$ are probability vectors on the same channels, and $S(\mathbf p)=-\sum_k p_k\ln p_k$ is Shannon entropy with $0\ln 0=0$. Division by $\ln 2$ scales $J$ to $[0,1]$.

For node $i$ in an $n_G$-node graph, the weighted distance to another node is the minimum sum of edge costs along a path. The probability vector $\mathbf p_i$ gives the fractions of the $n_G-1$ other nodes in each distance channel. The graphs in a collection share the same $B$ finite distance bins and a channel for unreachable nodes. The analyses use $B=30$. Averaging the node distributions gives $\mu_G=n_G^{-1}\sum_i\mathbf p_i$, with $B+1$ entries regardless of graph size. A singleton places unit mass in the first finite bin.

The dispersion of node-distance distributions within one graph is
\begin{equation}
\operatorname{NND}(G)=
\frac{S(\mu_G)-n_G^{-1}\sum_i S(\mathbf p_i)}
{\ln[\max(2,s_G)]},
\label{eq:nnd}
\end{equation}
where $s_G$ is the number of occupied channels of $\mu_G$, including the unreachable channel when populated. This scalar measures heterogeneity across the node-distance distributions. It is zero when the distributions coincide.

For the final term of equation~(\ref{eq:distance}), alpha centrality\cite{centrality} is normalised to unit sum and sorted in ascending order. Leading zeros pad the shorter vector to length $\max(n_G,n_{G'})$. Thus a five-node and a thirty-node graph have equally sized mean path distributions, one dispersion value each, and centrality vectors of length thirty after padding. The comparison uses descriptors invariant to node relabelling with common finite path support and affinity scale within each collection. The archived R and Python matrices agree within $4.40\times10^{-15}$ across the 96 reference graphs.

Equation~(\ref{eq:distance}) returns a single dissimilarity for each pair of graphs. For a collection of $m$ graphs, applying it to every pair gives the $m\times m$ matrix $\mathbf D$, with $D_{ab}=D_{\mathrm{geo}}(G_a,G_b)$. The matrix is symmetric and its diagonal is zero.

Five controls isolate retained information. We denote standardised node/edge counts and density by $D_{\mathrm{count}}$; degree-histogram divergence by $D_{\mathrm{deg}}$; original unweighted D by $D_{\mathrm{top}}$; the matched equal-edge formulation by $D_{\mathrm{eq}}$; and cosine distance between $32\times32$ boundary-occupancy images by $D_{\mathrm{img}}$. Thus $D_{\mathrm{eq}}$ changes only edge costs within equation~\ref{eq:distance}, while $D_{\mathrm{img}}$ tests spatial evidence available without constructing a field graph. These symbols are used consistently in the comparison figures.

\subsection{Step 3: Classify and evaluate the graphs with expert references}

Manual interpretation of a binary phase diagram involves a sequence of visual, thermodynamic, and quantitative analyses. First, the interpreter establishes the diagram’s frame by identifying the composition and temperature axes, their units, the two end-member components, and the pressure when specified. The phase regions are then identified, including the liquid, terminal solid solutions, and intermediate compounds, together with the single- and two-phase regions. The liquidus, solidus, and solvus boundaries are traced to locate characteristic features such as extrema and congruent melting points. Horizontal three-phase isotherms are examined to identify invariant reactions—including eutectic, peritectic, monotectic, eutectoid, and peritectoid reactions—and their associated temperatures and compositions, with consistency checked against the Gibbs phase rule.

The interpreter may further characterize the diagram by counting its phases, compounds, invariant reactions, and miscibility gaps, and by assigning a broad diagram type, such as isomorphous, eutectic, peritectic, or intermetallic-rich. For a selected composition and temperature, the phase assemblage is determined from the corresponding phase region; tie lines provide the equilibrium compositions of coexisting phases, while the lever rule estimates their relative fractions. Finally, the observed phase-diagram topology is interpreted in its thermodynamic context and compared with related systems, literature data, or CALPHAD assessments. In the present study, expert interpretation provides a reference for evaluating the structural organization of phase diagrams. In contrast to a full thermodynamic interpretation, the PhaseGraph comparison focuses on the arrangement and connectivity of phase regions and does not require explicit recognition of phase names.

Principal coordinates analysis (PCoA) uses positive eigenvalues of the double-centred squared distance matrix; the centring and elementwise-square conventions are defined in the SI.\cite{pcoa} The primary common protocol applies Ward clustering\cite{ward} to two positive coordinates, fixing eight Al and eight Ni clusters to the reference group counts. Expert memberships do not fit the descriptor or embedding. Counts retains its three standardised features. We also use all positive coordinates, average linkage on original distances, and metric and nonmetric multidimensional scaling (MDS) \cite{kruskal_mds}. The MDS controls use 20 random initialisations and seed 42; no setting is selected by maximising expert agreement. Adjusted Rand index(ARI)\cite{ari} and Normalized Mutual Information (NMI) \cite{nmi} compare partitions without requiring corresponding class numbers. Colour matching is solely for display. 

For enumeration, each unchanged human anchor is mapped to its predicted field. With $M$ distinct predicted fields containing anchors, $N_h$ human fields and $N_p$ predicted fields, correspondence F1 is $2M/(N_h+N_p)$. We also measure count MAE, exact counts and anchor-to-field bijections. This is a point-based enumeration test, not mask IoU or contact truth. Synthetic partitions instead provide analytic regions and contacts, matched by maximum-total-IoU assignment\cite{hungarian} at threshold 0.5\cite{voc}. Matched global and no-repair controls share every downstream operator. Confidence intervals use paired diagram or fixture bootstrap resampling;\cite{bootstrap} permutation tests preserve whole-diagram class sizes \cite{permutation_p}. Full protocols, including complexity strata, permutations, silhouette controls\cite{silhouette} and parameter sensitivity, are supplied in the SI.

\subsection{Step 4: Relate graph complexity to mixing enthalpy}\label{sec:step4}

As a downstream application, Step 4 asks whether the structure recovered from an archival diagram is associated with a thermodynamic property of the element pair that is independent of the image. We use the mixing enthalpy $\Delta H_{\mathrm{mix}}$, as a model descriptor of chemical affinity between the elements. More negative pair values favour unlike-atom interactions. Compound formation can add phase regions, motivating a test of whether graph node count covaries with $\Delta H_{\mathrm{mix}}$. The test uses element-pair values independently of the source images and expert classes.

The graphs are those of the 96 CompuTherm binary diagrams described earlier, comprising 53 Al-based and 43 Ni-based systems.\cite{computherm} The reference quantity is the tabulated pair mixing enthalpy $\Delta H_{\mathrm{mix}}$ (kJ\,mol$^{-1}$) from the Takeuchi--Inoue compilation of Miedema-model pair parameters, accessed through matminer.\cite{takeuchi2005,matminer} Each element pair is assigned one model value. Ni--Se is absent from this table, leaving 95 diagram records for the association analysis. Al--Ni is represented in both collections, giving 94 unique pairs when the collections are combined. From each graph we computed node count $N$, which provides the primary measure of graph size. Association with $\Delta H_{\mathrm{mix}}$ was quantified using Spearman's $\rho$. Systems were also divided by enthalpy sign, $\Delta H_{\mathrm{mix}}\geq0$ and $<0$, and their node-count separation was summarised by ROC AUC. The association within negative-enthalpy systems was assessed separately. The same protocol was applied to both collections with random seed 0.

\section{Results and discussion}

\subsection{Region recovery and comparison with manual interpretation}

The matched extraction controls and expert enumeration establish the image-derived regions used for graph comparison (Figs.~S1 and S2). Local repair gives exact region counts in 13/18 expert-checked diagrams, compared with 9/18 without repair and 5/18 under global repair. The SI reports the source images, repair comparisons, anchor correspondence and analytic contact tests.

An expert’s interpretation of a phase diagram integrates phase labels, invariant reactions, and thermodynamic context—knowledge essential for understanding an individual system, but difficult to apply consistently across hundreds of archival images. PhaseGraph addresses a complementary task: comparing many diagrams using a common structural representation. As summarized in Table~\ref{tab:manual_vs_phasegraph}, its advantages arise from its quantitative, systematic, and reusable workflow. First, comparison is quantitative: the 96 diagrams considered here yield 2,281 within-collection pairwise distances, enabling every diagram pair to be evaluated using the same geometric measure rather than relying on visual judgment. Second, the procedure is explicit and repeatable, with defined computational steps and parameters that can be documented and shared, reducing dependence on individual interpretation. Third, because PhaseGraph operates directly on diagram images without requiring phase-name recognition, it can be applied to archival figures with inconsistent, abbreviated, or illegible labels. Finally, its outputs—machine-readable region graphs and a distance matrix—can be reused for clustering, structural retrieval, and subsequent data-driven studies.

\begin{table}[H]
\centering
\caption{Comparison between manual phase-diagram interpretation and PhaseGraph.}
\label{tab:manual_vs_phasegraph}
\footnotesize
\begingroup
\renewcommand{\arraystretch}{1.15}
\setlength{\tabcolsep}{8pt}
\begin{tabularx}{\textwidth}{@{}>{\raggedright\arraybackslash}p{0.20\textwidth}>{\raggedright\arraybackslash}X>{\raggedright\arraybackslash}X@{}}
\toprule
\textbf{Aspect} & \textbf{Manual phase-diagram interpretation} & \textbf{PhaseGraph} \\
\midrule
\textbf{Primary objective} & Interpret phase equilibria and their thermodynamic meaning & Recover and compare the structural organisation of phase diagrams \\
\addlinespace[3pt]
\textbf{Input} & Phase-diagram images, phase labels, annotations, and supporting thermodynamic knowledge & Phase-diagram images \\
\addlinespace[3pt]
\textbf{Region identification} & Expert visually identifies and delineates phase regions & Phase regions are recovered through image processing and interference-restricted repair \\
\addlinespace[3pt]
\textbf{Phase-name dependence} & Phase labels are central to thermodynamic interpretation & Explicit phase-name recognition is not required for structural comparison \\
\addlinespace[3pt]
\textbf{Comparison across diagrams} & Qualitative assessment based on expert knowledge and selected features & Quantitative comparison using geometric costs and graph-derived distances \\
\addlinespace[3pt]
\textbf{Classification} & Expert-defined grouping based on visual and materials-science judgment & Unsupervised embedding and clustering of the graph-distance matrix \\
\addlinespace[3pt]
\textbf{Reproducibility} & May depend on expertise, interpretation criteria, and individual judgment & Uses a defined computational workflow and comparison protocol \\
\bottomrule
\end{tabularx}
\endgroup
\end{table}

\Needspace{.65\textheight}
\subsection{Expert and graph classifications share collection-dependent organisation}

Figure~\ref{fig:classes} compares expert groups and unsupervised partitions at identical PCoA coordinates. Expert classes are displayed as E1--E8 and unsupervised Ward clusters as C1--C8 within each collection. Under the common two-dimensional Ward protocol, $D_{\mathrm{geo}}$ gives ARI of 0.497 for Al and 0.758 for Ni, with corresponding NMI of 0.737 and 0.813. Whole-diagram permutation $p$ is 0.0001 for both fixed partitions. Agreement is stronger in Ni. The Al reference contains groups of sizes 3, 4, 2, 4, 21, 7, 9 and 3. Distance parameters were fixed before incorporating the labels.

\resultfigure{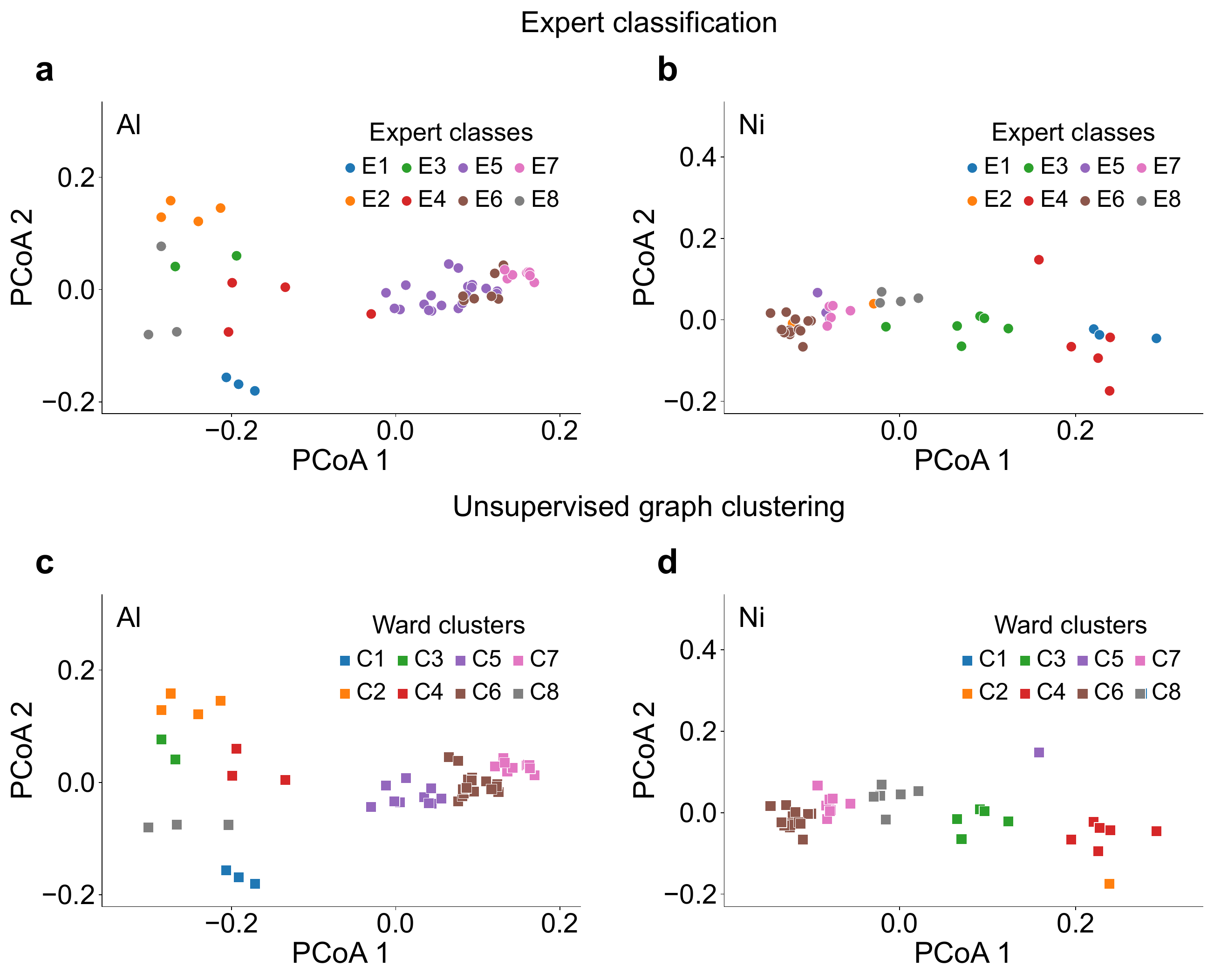}{Expert and graph classifications. (a,b) Al and Ni PCoA maps coloured by expert class. (c,d) The same coordinates coloured by Ward membership, with eight groups in each collection. E1--E8 denote expert classes (circles), whereas C1--C8 denote unsupervised Ward clusters (squares). Cluster colours and display numbers are aligned by maximum overlap solely for comparison; C labels do not denote expert classes.}{fig:classes}

Under the primary protocol, geometric D exceeds the five representation controls in both collections (Fig.~\ref{fig:projections}a,b). With all positive coordinates, its ARI is 0.601 for Al and 0.448 for Ni. Node and edge counts remain informative, with Ni count features giving ARI of 0.443. These controls show how both the representation and retained coordinate dimensions affect the partition.

The two rows in Fig.~\ref{fig:classes} use identical coordinates but different memberships. Expert grouping considers reaction types, phase identities, transformation pathways and liquidus morphology, while graph clustering uses contacts and relative geometry. Colours and C numbers are aligned to the expert groups for display only. In Al, expert class E5 contains nine diagrams assigned to C5 and twelve to C6; in Ni, all fourteen members of E6 fall within C6. The full contingency tables retain the remaining membership differences in the SI.

\Needspace{.46\textheight}
\subsection{Ordered distance matrices expose structure before projection}

Ordering each matrix by expert class reveals lower-distance blocks within the visual groups (Fig.~\ref{fig:matrices}). Mean within- versus between-class geometric distances are 0.187 versus 0.336 for Al and 0.168 versus 0.305 for Ni. These comparisons use the original pairwise matrix, with ordering applied for display.

\resultfigure{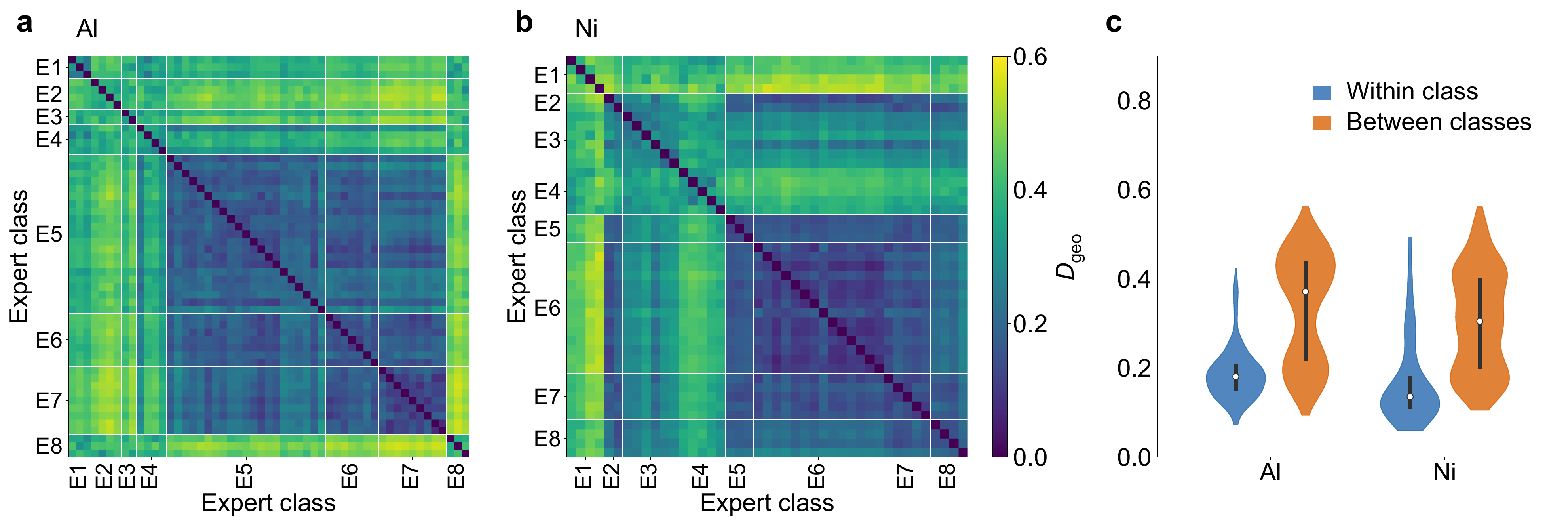}{Expert-ordered geometric distance matrices and pair-distance distributions. (a,b) Al and Ni on a common colour scale, shown to the right of panel b. White lines delimit classes E1--E8. (c) Within- and between-class distance distributions for Al and Ni. Each unordered diagram pair is included once. Violin widths show kernel density, white points indicate medians and thick black lines indicate interquartile ranges.}{fig:matrices}

Blocks overlap and individual pairs can cross reference classes. Expert silhouettes on the original distance matrices are 0.033 for Al and 0.058 for Ni. Class associations are therefore graded. The violins show pair-distance distributions. The bootstrap analysis resamples complete diagrams within classes and retains dependence among pairs sharing a diagram.

The same pairwise matrix supports structural retrieval: a query graph is ranked against a frozen collection using $D_{\mathrm{geo}}$, and each returned identifier links to its source diagram. This makes neighbouring structures inspectable even when their phase names differ. The neighbourhood and same-class pair controls in Figure~S9 assess this organisation alongside the fixed-group classification. Retrieval is calibrated within each alloy collection, with common path support and affinity scale. Candidate lists therefore express structural proximity under the declared representation, providing an organised starting point for subsequent materials assessment.

The block structure supplies an embedding-independent view of the comparison. Lower within-class distances occur directly in the original matrix, before PCoA or Ward is applied. At the same time, distances within an expert block can vary substantially, and neighbouring blocks can share similar pairs. The matrix therefore represents a graded structural neighbourhood: expert labels provide one interpretable ordering of this neighbourhood, while the stored pairwise values remain available for alternative groupings and source-image inspection.

\Needspace{.75\textheight}
\subsection{Projection consistency distinguishes distance organisation from a fixed partition}

Different projections retain related aspects of the distance structure (Fig.~\ref{fig:projections}). Two PCoA axes retain 50.8\% and 49.8\% of positive eigenvalue mass for Al and Ni. Their pair-distance Spearman correlations with $D_{\mathrm{geo}}$ are 0.936 and 0.918. Metric MDS gives 0.925 and 0.930, while nonmetric MDS gives 0.975 and 0.983. The loss of higher-dimensional information and the embedding objective affect where Ward divides the points.

\resultfigure{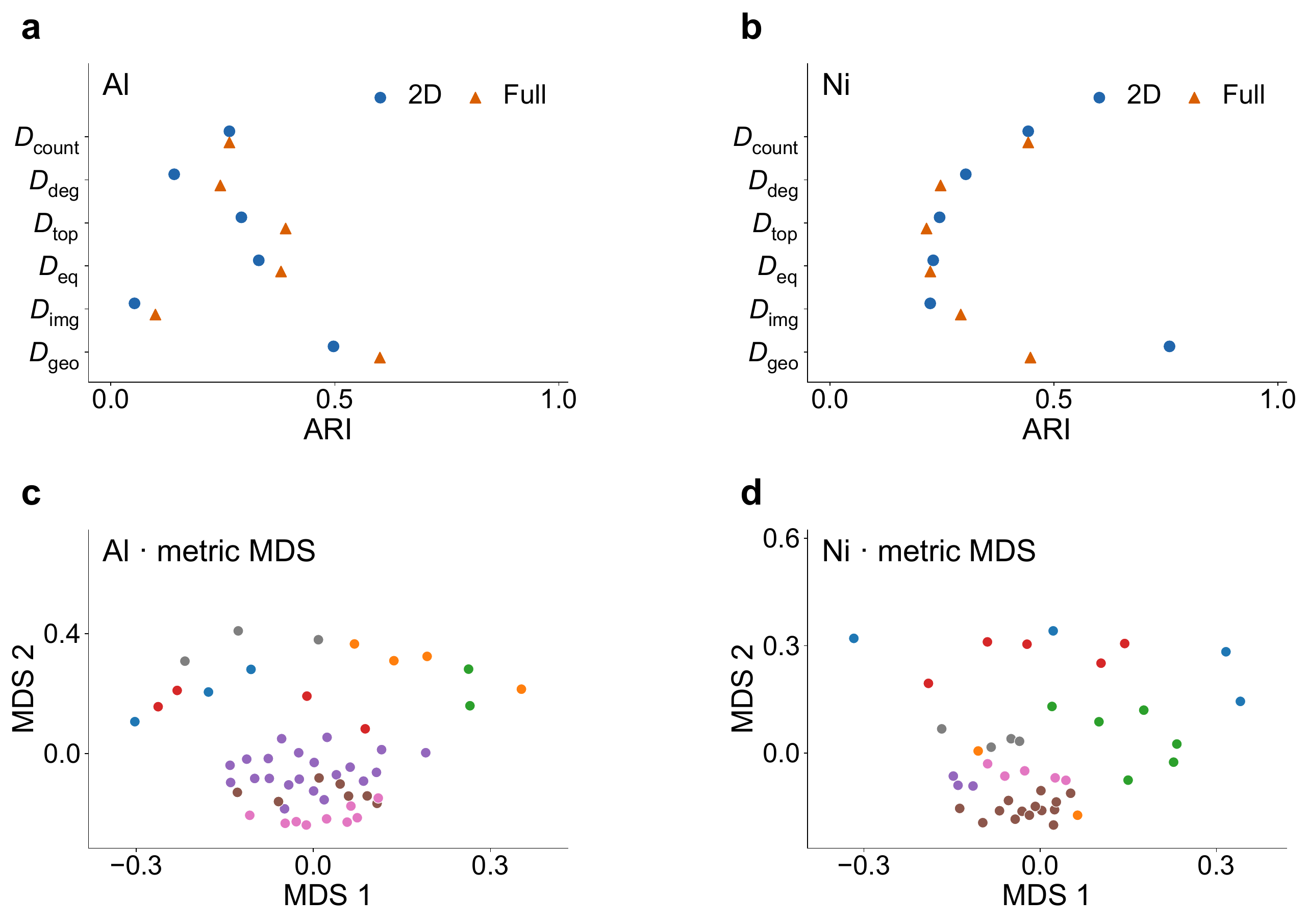}{Representation and projection controls for Al and Ni. (a,b) Fixed-group ARI for six representations using two or all positive PCoA coordinates; the count baseline uses its three standardised features in both cases. (c,d) Metric-MDS maps coloured by expert class. Nonmetric MDS and cross-method partition agreement are reported in the SI.}{fig:projections}

With the same group counts, metric-MDS ARI against expert classes is 0.201 for Al and 0.383 for Ni. Nonmetric-MDS ARI is 0.478 and 0.397. Figure~S7 reports agreement between partitions. The common PCoA protocol provides the principal partition, with the alternatives assessing its sensitivity.

These controls distinguish the information in a graph descriptor from the geometry of its display. A high distance-rank correlation can coexist with a changed Ward partition because clustering depends on relative separations near group boundaries. The original distance matrix is consequently the primary reusable result, with low-dimensional maps providing complementary views. Reporting both connects visually apparent groups to a reproducible quantitative object and makes the effect of dimensional reduction explicit.

\Needspace{.64\textheight}
\subsection{Graph size reflects compound-forming tendency and physics origin}
\label{sec:complexity}

\begin{figure}[H]
\centering
\includegraphics[width=\textwidth]{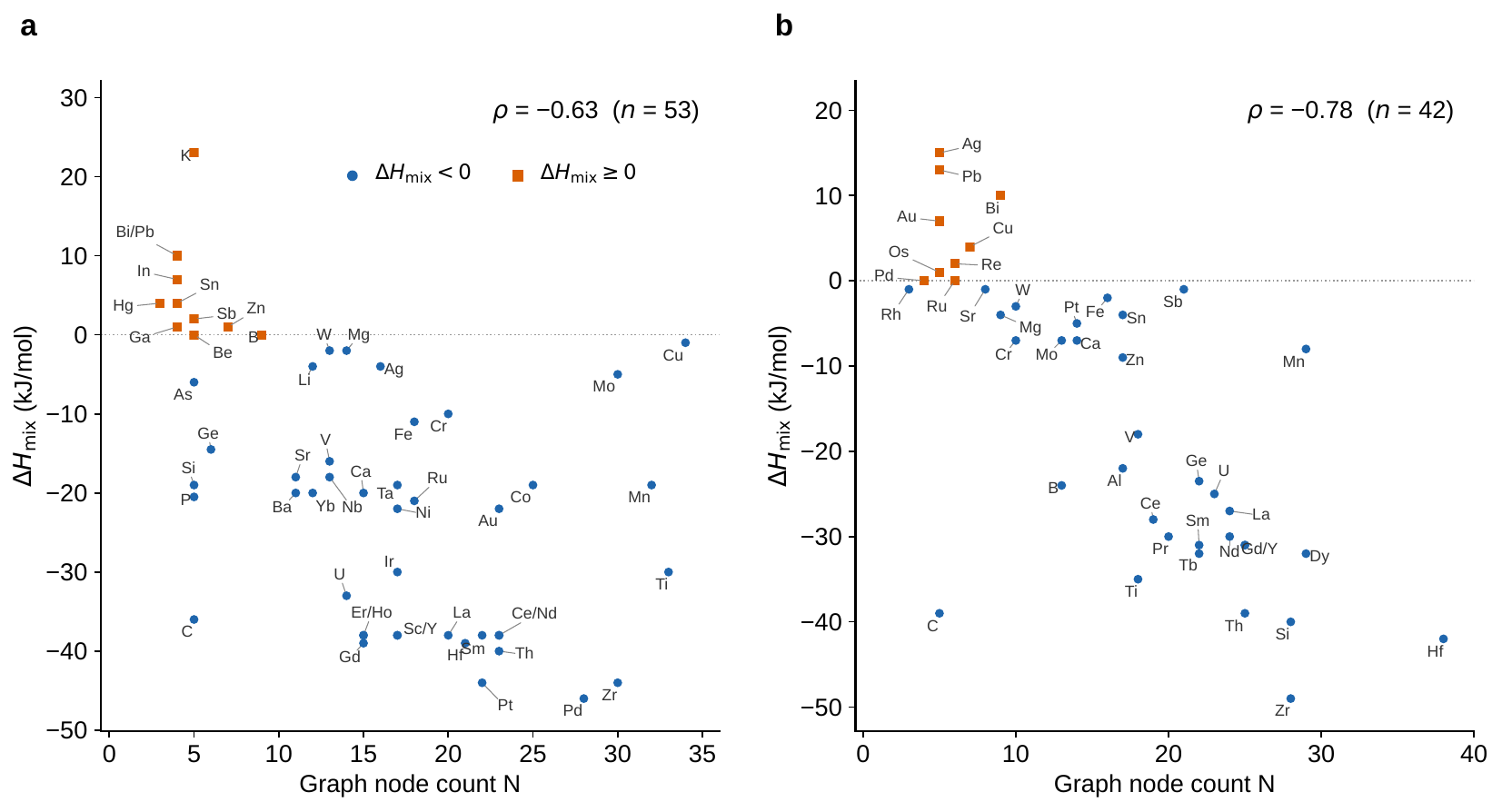}
\caption{Graph complexity and mixing enthalpy. Node count against the Takeuchi--Inoue mixing enthalpy for (a) Al- and (b) Ni-based systems, respectively. Orange squares indicate nonnegative enthalpy and blue circles negative enthalpy.}
\label{fig:complexity}
\end{figure}

Section~\ref{sec:step4} relates graph size to the tabulated mixing enthalpy of each element pair. Ni--Se lacks a tabulated value, leaving 53 Al-based and 42 Ni-based diagrams in this analysis. Node count is negatively correlated with $\Delta H_{\mathrm{mix}}$ in both collections (Fig.~\ref{fig:complexity} and Table~\ref{tab:complexity}): $\rho=-0.63$ for Al and $-0.78$ for Ni, with bootstrap intervals that exclude zero and permutation $p=0.0001$ in each case. Most of this association reflects the sign of the pair interaction. Systems with $\Delta H_{\mathrm{mix}}\geq0$ have small graphs (median $N$ of 4 and 5 for Al and Ni), whereas attractive systems have median node counts of 17 and 19, giving AUC values of 0.97 and 0.94. 

A negative $\Delta H_{\mathrm{mix}}$ favours a stable solid solution since the mixture is energetically more stable. In most cases, this property may lead to form the ordered compounds and intermetallic phases, contributing to a large graph with a great number of nodes. Intermetallic-rich systems such as Al--Cu, Al--Ti, Al--Mn and Ni--Hf accordingly have the largest graphs ($N=32$--38). In contrast, a positive $\Delta H_{\mathrm{mix}}$ opposes a spontaneous mixing, which limits mutual solubility and may cause a phase separation. In this regard, the binary system with positive $\Delta H_{\mathrm{mix}}$ is more prone to form a simpler network due to the absence of intermetallic phases. For example, in some binary systems such as Al--Pb, Al--Bi, Ni--Ag, and Ni--Pb, the number of nodes is quite small ($N=4$--9). Sinmilarly, pairs with $\Delta H_{\mathrm{mix}}\approx0$ may form extensive solid solutions, as in Ni--Cu and Ni--Pd, and are equally simple in topology. Both non-attractive cases therefore yield small graphs.

\begin{table}[!t]
\centering
\caption{Association between graph node count and the tabulated mixing enthalpy. $n$ is the number of systems (with the numbers of $\Delta H_{\mathrm{mix}}\geq0$ and $<0$ systems in parentheses). $\rho$ is Spearman's coefficient with 95\% bootstrap interval. AUC separates the two enthalpy classes by node count. The last column uses metal partners only.}
\label{tab:complexity}
\small
\renewcommand{\arraystretch}{1.15}
\begin{tabular*}{\linewidth}{@{\extracolsep{\fill}}lcccc@{}}
\toprule
Collection & $n$ ($\geq0$/$<0$) & $\rho$ (all systems) & AUC & $\rho$ (metal partners only) \\
\midrule
Al-based & 53 (11/42) & $-$0.63 [$-$0.80, $-$0.40] & 0.97 & $-$0.63 [$-$0.82, -0.34] \\
Ni-based & 42 (9/33) & $-$0.78 [$-$0.92, $-$0.55] & 0.94 & $-$0.90 [$-$0.95, $-$0.79] \\
\bottomrule
\end{tabular*}
\end{table}

However, several exceptions can be observed. Several binary systems with Al have small graphs have relatively low node (simple graphs) $N=5$--6 as shown in Fig.~\ref{fig:complexity}a, such as Al--Si and Al--Ge. One common place of these exceptions is that they have more non-metallic characteristic with 4 or more outermost-shell electrons, which is prone to form a covalent bond. Since these types of intermatallics including carbides and borides have fixed stoichiometric and form line compounds, the nodes and complexities of graphs in these cases are underestimated. 

As a result, the graph nodes in the system such as Al--P, Al--As and Al--C are only five as shown in  Fig.~\ref{fig:complexity}a while it shows a most negative $\Delta H_{\mathrm{mix}}\approx0$ value dur to the formation of the compound of fixed stoichiometry (AlP, AlAs and Al$_4$C$_3$). The same partner elements behave differently with Ni: Ni--Si ($N=28$), Ni--Ge ($N=22$) and Ni--B ($N=13$) form series of silicides, germanides and borides, which adds more complexity of the graphs thus the relationship between the graph nodes and $\Delta H_{\mathrm{mix}}$ follow the overall trend. The underestimation of nodes is much less significant compared to Al with only one type of line compound.

On the other hand, Al--Cu ($\Delta H_{\mathrm{mix}}=-1$~kJ\,mol$^{-1}$, $N=34$), Al--Mo ($-5$, $N=30$) and Ni--Mn ($-8$, $N=29$) carry many fields despite small enthalpies, reflecting different type of compounds, polymorphic transformations and wide homogeneity ranges, which may add up complexity of the graphs. Moreover, the rare-earth partners of Al share nearly identical enthalpies (about $-38$~kJ\,mol$^{-1}$) but span $N=15$--23, which could cause a deviation of the linear fitting in the enthalpy-graph relationship for the Al collection.

The result indicates the number of regions that PhaseGraph recovers from a diagram is associated with the tendency of the two elements to form intermediate phases, and it separates attractive from non-attractive pairs. Therefore, it could be treated as a strong descriptor of thermodynamic property of a wide range of binary systems, which could facilitate a thermodynamic-driven materials design for the high strength yet ductile alloy development\cite{meng2025negative}.

\FloatBarrier
\section{Conclusions}

PhaseGraph converts archival phase-diagram images into reusable networks of phase regions, linking boundary recovery, structural representation and quantitative comparison. Its physical construction preserves region identity and shared-boundary contacts, while geometric network dissimilarity accommodates different graph sizes without requiring phase-name correspondence. Expert-checked enumeration establishes region recovery, and references for all 96 Al- and Ni-based diagrams connect network organisation to materials-informed visual classification. Ordered matrices and projection controls distinguish pairwise structural relationships from the partition selected in a low-dimensional display. As a downstream task, graph size is associated with the mixing enthalpy of the constituent element pair in the Al- and Ni-based collections, mainly by separating repulsive from attractive systems; within attractive systems the association is weaker and varies. Graph size can be treated as a strong descriptor of mixing enthalpy for a wide range of binary systems. The resulting machine-readable graphs make archived structural knowledge searchable and comparable. In a materials-discovery workflow, these networks can organise candidate systems by structural resemblance and supply complementary descriptors alongside composition, temperature and thermodynamic data; the enthalpy association shows that such descriptors can be tied to a property of the element pair that is independent of the image. Combining this structural layer with property objectives and thermodynamic models offers a route towards inverse alloy-design applications. The planar construction also motivates extension to pseudobinary sections, which share the rectangular geometry, and to ternary isothermal sections, where we would test whether distances between binary subsystems anticipate distances between ternary sections; with its own boundary conventions and validation.

\section*{Data availability}

The PhaseGraph software, installation instructions, usage documentation and runnable synthetic examples are available at \url{https://github.com/KeyuanLai/PhaseGraph}.

\section*{Acknowledgements}

This work was supported by the Strategic Priority Research Program of the Chinese Academy of Sciences (Grant No. XDC0150203), the National Natural Science Foundation of China (Grants No T2325004 and 52161160330), the Advanced Materials-National Science and Technology Major Project (Grant No 2024ZD0606900), and the Talent Hub for “AI+ New Materials” Basic Research.

\section*{Author contributions}
Y.L. and K.L. contributed equally to this work. Y.L. conceived the study, performed the graph-human structural comparison, statistical validation and mixing-enthalpy analysis, and wrote the original draft. K.L. designed the graph representation and dissimilarity analysis, implemented the region-recovery and repair algorithms, and carried out the benchmark and reproducibility tests. W.B., T.Y., G.Z. and W.Z. contributed phase-diagram expertise, curated the expert classification references and performed the region-enumeration validation. J.M. supervised the computer-vision and graph-comparison methodology and contributed to data analysis. W.Z. and P.G. conceived and supervised the project, acquired funding and provided resources. All authors discussed the results, reviewed and edited the manuscript, and approved the final version.

\appendix
\section{Software implementation details}
\label{app:implementation}

The region graph records contacts and relative spatial arrangement. Representation controls and collection-level evaluation assess how these retained features contribute to structural comparison.\cite{dd_metrics,matbench} Phase semantics and learned relational representations provide complementary information; crystal-graph methods offer a related example of graph inputs in materials modelling.\cite{cgcnn}

Pixel resolution, aspect ratio and displayed ranges affect the extracted object. Width normalisation improves repeatability after magnification; downsampling can remove boundary information (Fig.~S3). Narrow regions and text-covered traces are the main image-level sources of uncertainty. The expert anchors evaluate region enumeration and correspondence. Analytic fixtures supply contact truth, and the expert visual groups provide a separate classification reference. The source references and evaluation protocols are specified in the SI.

The construction applies to planar partitions. Ternary isothermal sections and pseudobinary diagrams are extension targets with explicit boundary, semantic and coordinate conventions. Temperature--composition surfaces and higher-dimensional phase spaces require surface- or volume-aware representations and dedicated validation.

\begin{samepage}
Seventeen software contract tests and 13 isolated-wheel CLI runs cover the released interfaces. The implementation uses NumPy, SciPy, NetworkX, scikit-learn and Matplotlib.\cite{numpy,scipy,networkx,sklearn,matplotlib} Fixed parameters, source hashes and executable commands support numerical provenance\cite{dd_provenance} and FAIR reuse.\cite{fair} The SI describes the optional continuous encoding and coupled extraction-sensitivity diagnostic.
\par\end{samepage}

%% file: supplementary-content.tex
\section{Sources, expert classifications and enumeration references}

The dataset contains 53 Al-based and 43 Ni-based diagrams. Expert class memberships are listed in \path{data/expert_labels/}. The eight Al class sizes are 3, 4, 2, 4, 21, 7, 9 and 3. The eight Ni class sizes are 4, 2, 6, 5, 3, 14, 5 and 4. Classes are displayed as E1--E8 in each collection. SHA-256 checksums link the 96 classified images to the extraction inputs.

Expert classifications considered symmetry, morphological complexity, invariant reactions, crystallisation contours, transformation pathways and liquidus temperatures. The graph descriptor uses region contacts and relative geometry. A separate enumeration reference comprises 18 diagrams, nine per collection, with 275 interior anchors. Ten experts independently checked these diagrams and agreed on the enumeration.

Graphs and explicit node lists, including isolated nodes, are provided in \path{data/graphs/}. For Al--Sb, the per-image graph contains eight contacts and reproduces the reference weighted matrix. A seven-contact flat export is included in \path{data/source/archived_flat_edges/}. The per-image graph is used throughout the analyses.

For enumeration, diagrams were divided into three equal-count complexity strata within each collection using their extracted region counts. Three diagrams per stratum were sampled without replacement with seed 20261016. The annotation interface showed source images with the extracted counts hidden. The agreed annotation set is stored in \path{data/human_validation/annotations/representative_expert_export.json}. Expert confirmation is recorded separately from this export. Because one agreed annotation set was recorded, inter-rater variation was not estimated.

Each source-pixel anchor is assigned to its predicted region. Anchors on walls or background are unresolved, and several anchors in one component contribute one distinct correspondence. All predicted regions enter the F1 denominator. Local repair gives diagram-weighted F1 of 0.94974 and pooled F1 of 0.96390. Counts agree in 13/18 diagrams, with one-to-one anchor correspondence in 8/18. These are point-based enumeration measurements. Per-region outcomes are recorded in \path{results/human_validation/}.

\section{Step 1 parameters and matched extraction controls}

Boundary evidence uses HSV H 90--145 for blue and H 0--12 or 168--180 for red, with S and V minima 35. Frame detection searches dark projections in the outer 15\% bands, with the fallback detector used when this search fails. Dark connected components intersecting coloured traces define repair neighbourhoods. Directional kernels have sizes 3, 5 and 7, with eight-pixel context. The graph is constructed after thinning, one-pixel dilation and an outer wall five pixels thick. Minimum region area is 20 pixels. Two-pixel wall probes and three supporting wall pixels define a contact. OCR is not used to determine regions or contacts. Coloured transition traces contribute to the displayed partition; distinguishing magnetic ordering from other boundary semantics requires additional annotation.

No-repair, global and local controls start from the same cleared mask. Global repair takes the union of the same directional closings over the complete plot; local repair confines their use to interference neighbourhoods. Every downstream operation is identical. The controlled repair benchmark uses development seeds 0--23 and held-out seeds 24--47. Four interference conditions and two repair settings give 192 held-out extractions. Analytic masks and positive-length contacts define truth. Maximum-total-IoU assignment uses threshold 0.5. Metrics include node F1, contact F1 and exact graph recovery; these contact measures concern analytic fixtures, not the human enumeration anchors.

The additional repair benchmark uses seeds 72--95, clean and combined-interference conditions, and three repair strategies: 144 extractions. Narrow-region controls contain three analytic regions, middle widths 4, 6, 8, 12 and 20 pixels, and six translations per width: 90 extractions. Translations are fixed controls, not independent region families. Local repair preserves every clean narrow control; global closing loses the narrowest regions. The real-image example in Figure S1b,c shows the corresponding loss and preservation of a narrow region.

\section{Step 2: graph-distance definitions and numerical checks}

For $B=30$ common finite bins, support ends at 1.000001 times the largest finite shortest path among fitting graphs. A further channel records unreachable nodes. Each non-singleton node histogram excludes self distance; $\mu_G=n^{-1}\sum_i p_i$. In the historical profile, with Shannon entropy $H$ and $s_G$ occupied mean channels,
\begin{equation}
\operatorname{NND}(G)=\frac{H(\mu_G)-n^{-1}\sum_iH(p_i)}{\log[\max(2,s_G)]}.
\end{equation}
Jensen--Shannon divergence is normalised by $\log2$. Affinity is $A_{ij}=\exp(-\ell_{ij}/\sigma)$ using the gallery median cost $\sigma$. Set $a=0.85/\rho(A)$ and let $\mathbf q$ be normalised node strength. Alpha centrality is $(I-aA^{\mathsf T})^{-1}\mathbf q$, subsequently normalised, sorted and left-padded with zeros. A zero-strength graph uses uniform $\mathbf q$ and zero attenuation; a singleton has unit mass in the first finite channel. The geometric distance uses weights $(0.45,0.45,0.10)$ as in main equation 2. Original D has a separate centrality construction and complement contribution; the equal-edge control retains the geometric formulation and changes only costs to one.

Histograms and affinity scale are fixed within a collection. The strict query policy rejects finite paths beyond fitted support; an optional finite-tail policy adds a dedicated finite overflow channel before the unreachable channel. It is zero on every fitting graph, so all reference distances remain unchanged. Exceeding support is retained as query metadata. Numerical ranking rounds to 12 decimals and then sorts identifiers, while exported distances keep full precision. Main classification comparisons use hard-bin encoding, diagonal normalisation and the fixed gallery calibration.

\begin{table}[htbp]\centering
\caption{Numerical agreement between R and Python distance matrices.}
\begin{tabular}{lrrr}\toprule
Collection & Diagrams & Geometric D maximum difference & Original D maximum difference\\\midrule
Al &53&$4.40\times10^{-15}$&$8.95\times10^{-10}$\\
Ni &43&$3.40\times10^{-15}$&$6.33\times10^{-10}$\\\bottomrule
\end{tabular}\end{table}

Across the 96 graphs, the Python implementation agrees with the R geometric distance matrices within $4.40\times10^{-15}$. Table~S1 reports the collection-specific numerical comparisons. Extraction accuracy is evaluated separately using the region-enumeration reference and synthetic partitions.

\section{Step 3 representations, projections and statistics}

The six representations in main Figure 4 isolate counts, degrees, topology, equal-edge costs, boundary image and geometry. Count features are node count, edge count and density, standardised within each full collection. Degree divergence is the square-root normalised Jensen--Shannon divergence of degree histograms. The image comparator takes average coloured-boundary occupancy in a $32\times32$ grid of the archived plot ROI, followed by cosine distance; no image encoder is trained. Stored matrix labels are aligned before analysis.

PCoA diagonalises $\mathbf B=-\mathbf C\mathbf D^{\circ2}\mathbf C/2$, where $\mathbf C=\mathbf I-\mathbf1\mathbf1^{\mathsf T}/N$ and $(\mathbf D^{\circ2})_{ij}=D_{\mathrm{geo}}(G_i,G_j)^2$. Positive eigenpairs give coordinates $X=V_+\Lambda_+^{1/2}$.

The primary partition uses Ward clustering on two positive PCoA coordinates, with eight groups in each collection. The full-coordinate controls use 41 positive coordinates for Al and 33 for Ni. Negative absolute eigenvalue mass fractions are 0.008709 and 0.006569. Count features retain three standardised coordinates. Average linkage is also applied directly to the original matrix.

Metric and nonmetric MDS use two dimensions, 20 random starts, a maximum of 3000 iterations, convergence tolerance $10^{-9}$ and seed 42. Normalised algorithm stress and raw-distance residuals are exported separately; nonmetric stress is computed from fitted monotone disparities. Ward clustering uses the same collection-specific group count for each embedding. Cross-method ARI compares the resulting partitions. Spearman correlation compares embedded pair distances with the original matrix.

Cluster colours are aligned with expert classes by maximum-overlap assignment after clustering. ARI and NMI use the original assignments and are invariant to numbering. For display, class identifiers 01--08 are written E1--E8. Figure S11 compares seeds 0--9 and 42 for two-dimensional and full-coordinate k-means. Each fit uses 20 initialisations and eight groups.

The fixed-protocol ARI test uses 9999 whole-diagram label permutations preserving class sizes. The Monte Carlo value is $(1+e)/10000$, where $e$ is the number of permuted scores at least as large as observed. Both collections give $p=0.0001$, testing association between the fixed partitions and expert labels. Ordered matrices are sorted by expert class and diagram identifier. Within- and between-class means exclude the diagonal and count each unordered pair once. Confidence intervals use 2000 diagram-bootstrap samples drawn within expert class; pair weights are the products of the endpoint multiplicities.

Enumeration comparisons use nine diagrams per collection. Figure S1d shows observed exact-count fractions as bars. Figure S9 compares three-neighbour purity and same-class pair AUC, with query self-neighbours excluded. Figure S10 provides the complete fixed-group expert-concordance comparisons.

\section{Error propagation and rendering repeatability}

Curved fixtures use seeds 48--71 and inverse warp
\begin{equation}
x_{\rm source}=x-A\sin[\pi(x-40)/560]\sin[2\pi(y-40)/400]
\end{equation}
inside a $560\times400$ plot, with $A=0,12,24$ pixels. The monotonic map preserves analytic contacts. Clean repaired images and occluded images with repair off/on produce 216 extractions. A common calibration isolates paired error propagation. Each query is compared with the other 23 analytic fixtures at its amplitude. Metrics are contact F1, distance MAE, rank correlation and top-three overlap. Improvement intervals first average amplitudes within seed and then resample 24 seed blocks. Figure S2 shows the results; Figure S6 shows one fixture's image, partition and graph.

Rendering tests use a systematic selection of 18 Al- and Ni-based diagrams. Each is scaled by 0.75, 1.25 and 2.0, JPEG-compressed at quality 60 and 85, and horizontally stretched by 0.8 and 1.2. Native and width-1024 adapters yield 252 runs. Masks are mapped back before IoU assignment. Each diagram's original extraction is the repeatability reference. Strict query rejection contributes zero usable top-three overlap.

At twofold magnification, width normalisation increases mean contact-repeatability F1 from 0.815 to 0.999 for the retained collections. At scale 0.75, F1 changes from 0.967 to 0.941. Figure S3 also reports JPEG compression and aspect-ratio perturbations.

Three Southampton teaching images with blue backgrounds and white traces were processed as an external-format control. The extractor returned 111--135 nodes, with candidate colour coverage of 96.1--97.2\%. A post hoc coverage threshold of 35\% rejects these images while accepting all 96 study images. This threshold is a format screen; it has not been calibrated as a confidence estimate. Source URLs and hashes are provided in \path{results/external_format/}.

\section{Optional coordinate and continuous-encoding diagnostics}

The optional axes profile uses
\begin{equation}
\ell^{\rm axes}_{ij}=\frac{1}{\sqrt2}\sqrt{[(x_i-x_j)/W]^2+[(y_i-y_j)/H]^2}.
\end{equation}
For fixed contacts and representative points, this cost is invariant to independent positive axis scaling. All neighbour sets are preserved within roundoff across 192 fixed-graph stretching tests. Gallery and query graphs must use the same coordinate convention. Main-text analyses use diagonal normalisation.

The optional continuous encoding changes finite-path assignment and the node-dispersion denominator. Let width be $h$, centres $a_b=(b+1/2)h$, $b=0,\ldots,B-1$. Between adjacent centres, $\phi(t)$ assigns mass $1-u,u$, where $u=(t-a_b)/h$. Below the first centre, mass stays there; from the last centre to support $Bh$, it stays at the final finite centre. Above $Bh$, finite-tail encoding assigns $(1-v)\mathbf e_{B-1}+v\mathbf e_T$, $v=\min[1,(t-Bh)/h]$. Unreachable paths retain a distinct one-hot channel. For $n>1$, set $p_i=(n-1)^{-1}\sum_{j\ne i}\phi(d_{ij})$; singletons retain the unit-mass convention above, and replace the historical dispersion denominator by $\log(B+2)$. Affinity, centrality and weights stay unchanged. A matched hard-bin control changes only that denominator.

For fixed positive-cost topology and frozen calibration, shortest paths are minima of finitely many continuous simple-path sums. If each edge changes by at most $\delta$, each finite path changes by at most $(n-1)\delta$. The basis has piecewise $L^1$ slope at most $2/h$, giving
\begin{equation}
\|p_i-p_i'\|_1\leq\min[2,2(n-1)\delta/h].
\end{equation}
Entropy on a finite simplex, the fixed dispersion denominator, centrality normalisation, sorting and Jensen--Shannon square roots preserve continuity for fixed positive-cost topology and frozen calibration. The bound does not cover changes in graph contacts. Under strict encoding, it applies within the accepted support.

The encoding benchmark uses gallery seeds 144--159 and query seeds 160--175, with three amplitudes and two conditions, giving 96 synthetic queries and 288 extractions. Mean oracle top-three loss is 0.19097 for hard bins, 0.17708 for the denominator-only control and 0.06250 for continuous encoding. The paired continuous-minus-hard-bin difference is $-0.12847$, with seed-bootstrap interval $[-0.20139,-0.05208]$. The fixed-contact jitter display uses the 96 Al and Ni graphs. Each profile is normalised by its own positive reference-distance median.

\section{Coupled extraction hypotheses and ranking stability}

For a query image, local repair, no repair and global repair provide three specified extraction scenarios. Each resulting graph is compared with the same frozen gallery. Let $d_{hj}$ denote its distance to candidate $j$ under scenario $h$, and let $S$ be the nominal top-$k$ set from local repair. The coupled margin is
\begin{equation}
m_C(S)=\min_h\left[\min_{j\notin S}d_{hj}-\max_{i\in S}d_{hi}\right].
\label{eq:coupled}
\end{equation}
When $m_C(S)>\varepsilon$, every selected candidate precedes every nonmember under each extraction scenario. The selected set is preserved; its internal ordering can vary. Candidate distances are rounded to twelve decimal places and $\varepsilon=10^{-10}$. A failed extraction scenario returns an incomplete result and blocks certification. The guarantee applies to the three extraction scenarios defined above.

For the independent-interval control, set $L_j=\min_h d_{hj}$ and $U_j=\max_h d_{hj}$. Its margin is
\begin{equation}
m_B(S)=\min_{j\notin S}L_j-\max_{i\in S}U_i.
\label{eq:box}
\end{equation}
For each scenario, the smallest outside distance is at least $\min_{j\notin S}L_j$ and the largest inside distance is at most $\max_{i\in S}U_i$. Therefore $m_C(S)\geq m_B(S)$. The coupled calculation preserves shared changes across candidate distances. For example, one selected and one outside candidate with distance rows $(1,3)$ and $(101,103)$ have coupled margin 2, while the independent box gives $3-101=-98$. The interface also reports best and worst candidate ranks, the intersection of scenario top-$k$ sets and their union.

The analytic benchmark uses gallery seeds 96--111, query seeds 112--143, warp amplitudes 0, 12 and 24 pixels, and a frozen finite-tail calibration. Clean and interference conditions provide 192 queries. A separate 96-query challenge removes an entire internal boundary without a dark-interference cue. Three extraction scenarios per query produce 864 extractions. Oracle top-three loss is one minus overlap with the analytic query's top-three set. Coupled margin, nominal third-to-fourth distance gap and node-count disagreement are evaluated as selection scores; uncertainty resamples query seeds in blocks. The erased-boundary challenge tests changes outside the chosen repair scenarios.

The real-image diagnostic uses the same three scenarios for the 18 expert-enumerated Al and Ni diagrams, giving 54 extractions. It preserves top-three sets for five queries with the coupled margin and three with the independent box. Maximum candidate-distance spread is compared with count disagreement, graph size and random review as retrospective error-prioritisation measures. Records, settings and scenario graphs are supplied in \path{results/retrieval_stability/}; the implementation is \path{src/phasegraph/stability.py}. Main classification results use the local-repair graphs.

\section{Data and code availability}

The PhaseGraph software, installation instructions, usage documentation and runnable synthetic examples are available at \href{https://github.com/KeyuanLai/PhaseGraph}{https://github.com/KeyuanLai/PhaseGraph}. The source phase-diagram collection is provided by \href{https://computherm.com/phase_diagrams}{CompuTherm}. The mixing-enthalpy reference and matching procedure are described in Section~\ref{sec:thermodynamic}.

\begin{figure}[H]\centering\includegraphics[width=\textwidth]{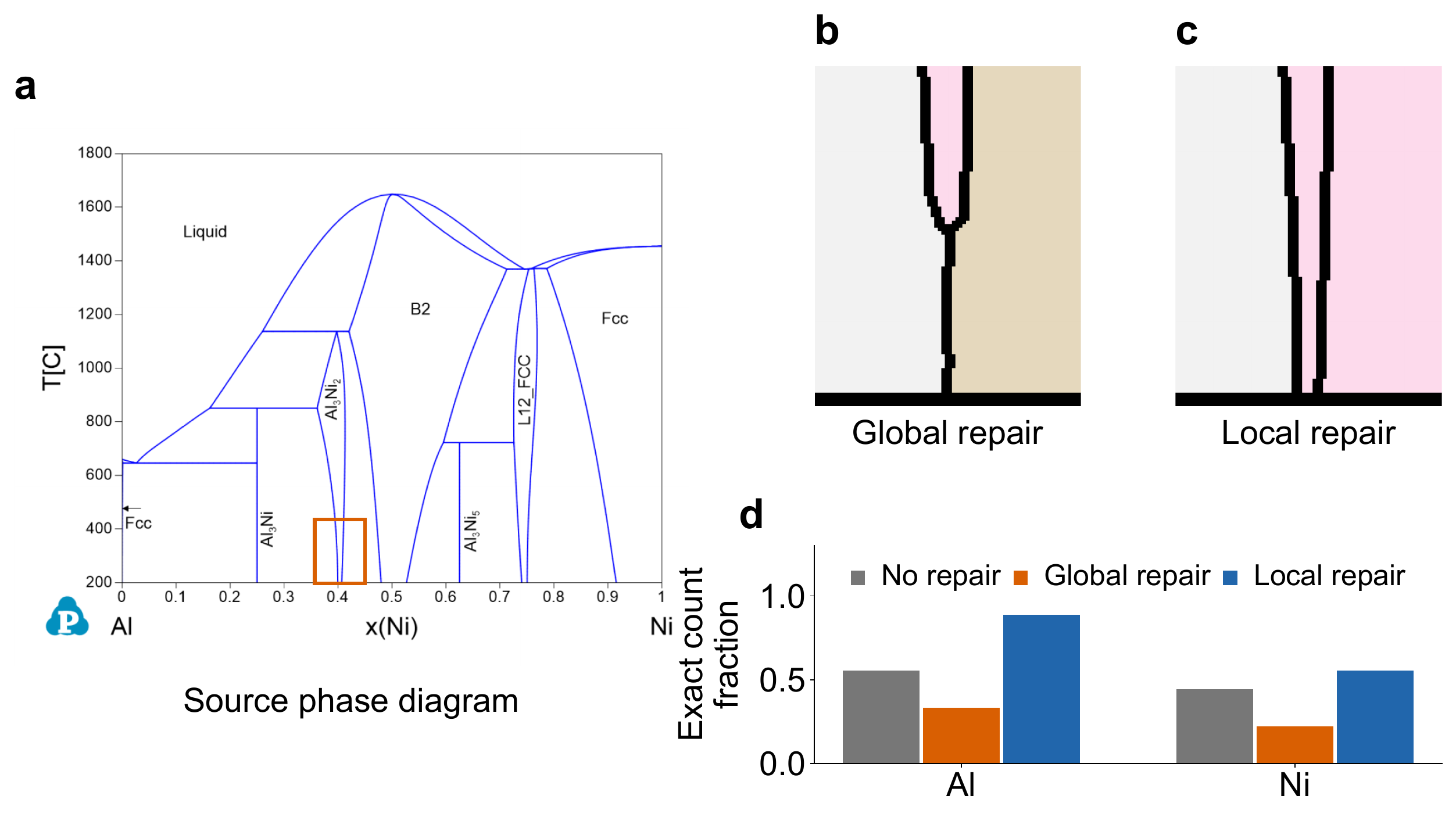}
\caption{Real-image repair and region enumeration. (a) Full Al--Ni source diagram with the comparison crop marked in orange. (b,c) Global and local repair of the same crop. (d) Exact region-count agreement for nine Al and nine Ni diagrams under each strategy. Bars are observed collection fractions.}\label{fig:repair}
\end{figure}

Local repair combines boundary reconstruction with preservation of narrow phase regions. The Al--Ni source crop in Fig.~S1a--c shows a narrow region between nearby phase boundaries. Global closing joins these boundaries and removes part of the region, whereas local repair preserves the separation. The same behaviour was examined in 30 clean synthetic narrow-region controls. Local repair and no repair preserve all reference partitions, while global repair yields mean contact F1 of 0.600 and exact graph recovery in 60.0\% of cases. In a separate set of 24 synthetic partitions with text and arrows, local and global repair both achieve mean contact F1 of 0.998, compared with 0.640 without repair. Curved-fixture tests assess the propagation of contact changes to distances and neighbour rankings (Fig.~S2).

The real-image evaluation uses 18 expert-checked Al- and Ni-based diagrams (Fig.~S1d). Local repair achieves mean anchor-correspondence F1 of 0.947 for Al and 0.952 for Ni. Across the 18 diagrams, mean F1 is 0.950 for local repair, 0.948 without repair and 0.917 for global repair. Exact region-count agreement is obtained in 13/18 diagrams (72.2\%) with local repair, compared with 9/18 (50.0\%) without repair and 5/18 (27.8\%) with global repair. Local repair gives exact counts in eight Al and five Ni diagrams.

Against 275 expert region anchors, local repair produces 279 regions with 267 distinct matched components. Complete anchor-to-region correspondence occurs in 8/18 diagrams. Region-count agreement and anchor correspondence provide complementary assessments because equal counts can coexist with compensating merges and splits. The synthetic controls evaluate contact recovery, while the expert reference evaluates enumeration and correspondence in real images.

\begin{figure}[H]\centering\includegraphics[width=\textwidth]{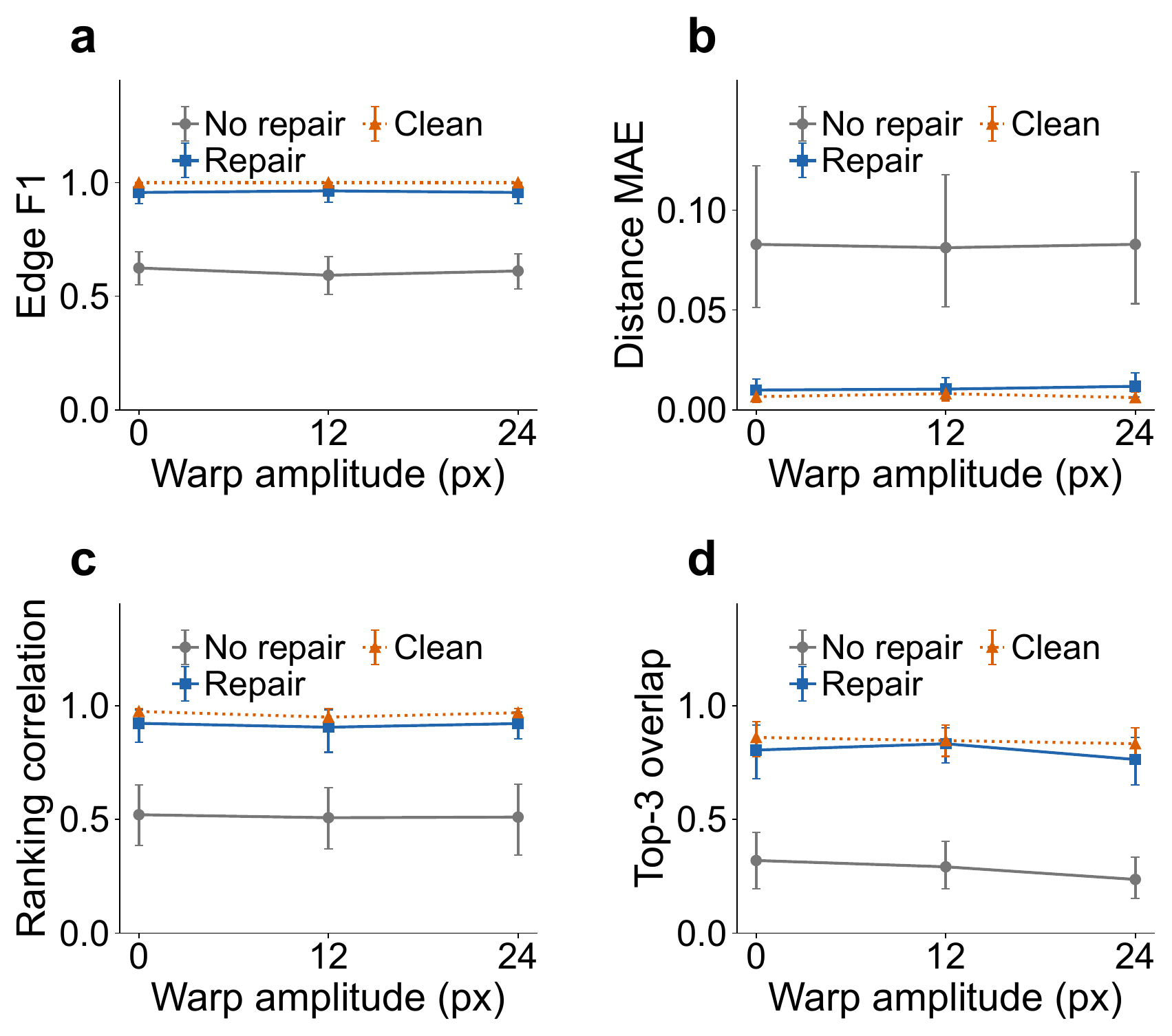}
\caption{Extraction errors propagate into graph comparison. Contact F1, reference-distance MAE, ranking correlation and top-three overlap across 24 curved fixtures and three amplitudes. Grey and blue show occluded inputs without/with local repair; orange is clean extraction. Intervals resample fixture seeds. Analytic masks and graphs define truth.}\end{figure}

Without repair, contact loss is accompanied by larger graph-distance errors and lower neighbour-ranking correlation and top-three overlap across all three warp amplitudes. Local repair brings these quantities close to the clean-image values (Fig.~S2). The comparisons use the same 24 partitions and gallery, with amplitudes averaged within each fixture before bootstrap resampling.

\clearpage
\begin{figure}[H]\centering\includegraphics[width=\textwidth]{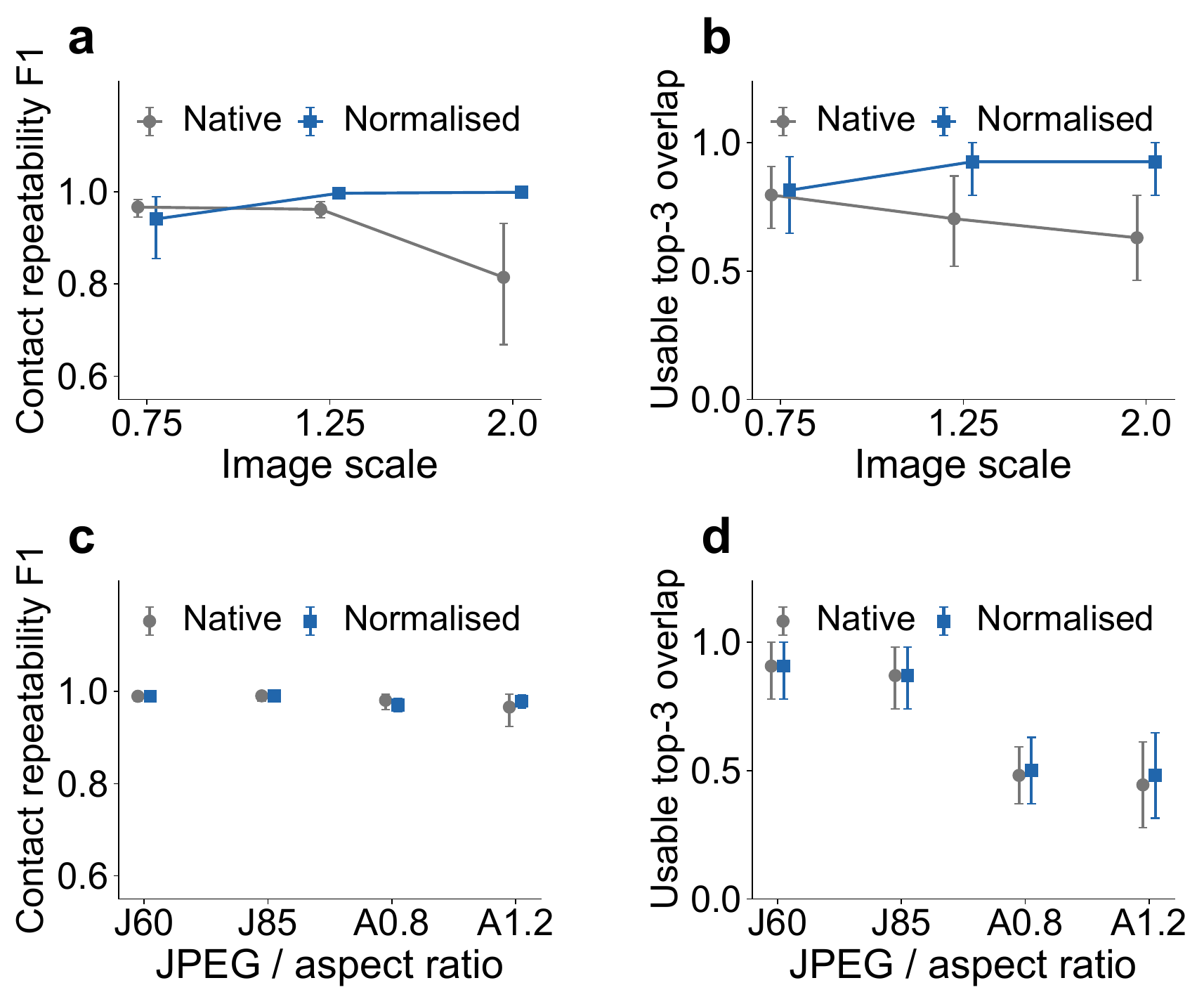}
\caption{Rendering repeatability for 18 selected Al- and Ni-based diagrams. Native and width-normalised processing are compared under scaling, JPEG compression and horizontal stretching. Each original extraction is the repeatability reference. Strict rejection contributes zero usable top-three overlap.}\end{figure}

The largest magnification effect occurs at scale 2.0, where mean contact-repeatability F1 changes from 0.815 to 0.999 after normalisation. Downsampling removes boundary pixels, so its effects differ from magnification.



\clearpage
\begin{figure}[H]\centering\includegraphics[width=\textwidth]{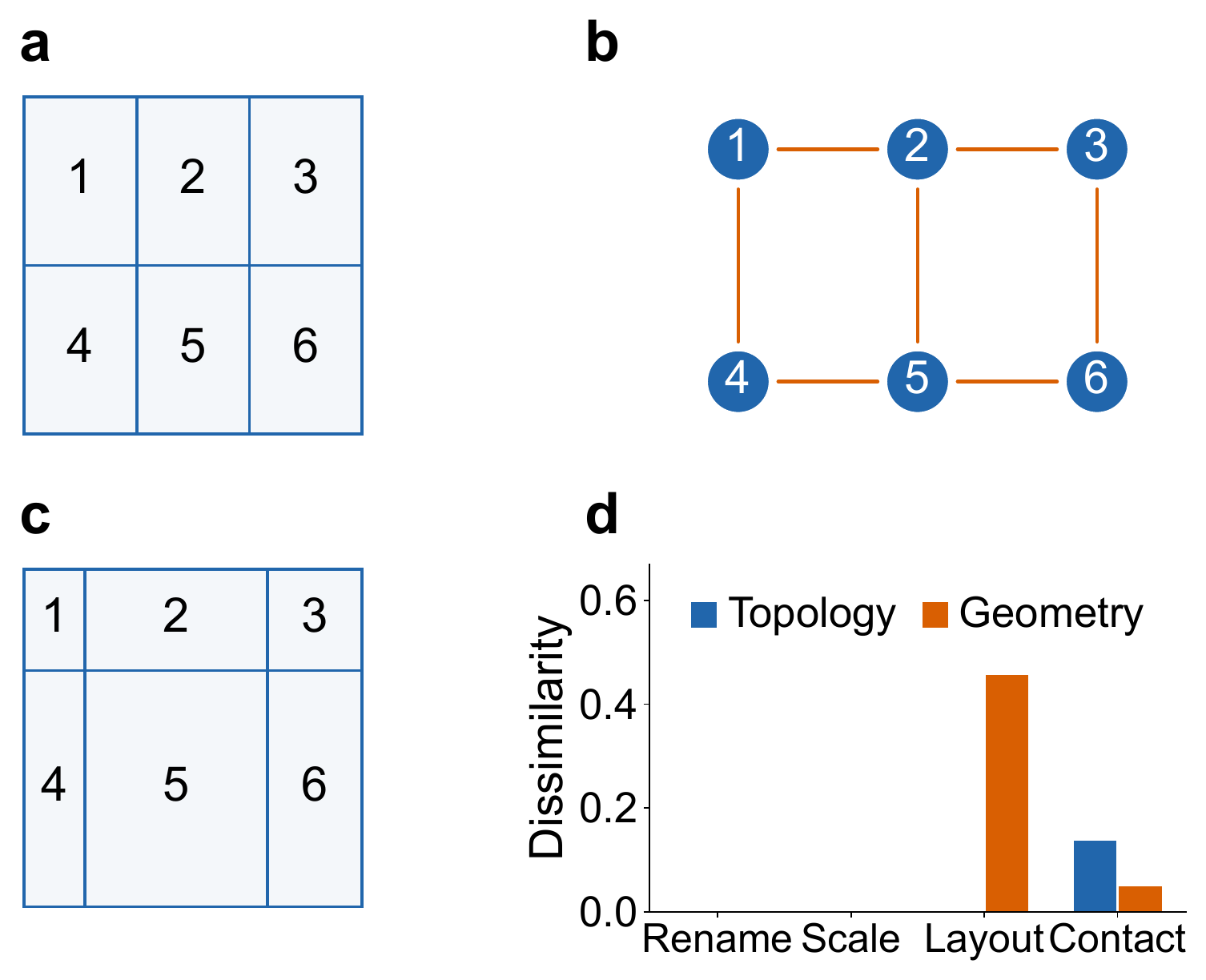}
\caption{Controlled representation properties. (a) Reference planar partition; (b) its graph; (c) a relayout with identical contacts; (d) effects of renaming, uniform scaling, relayout and deleting a contact. Original unweighted D and geometric D respond to different retained information. Distances are computed directly from the specified graphs.}\end{figure}

Node renaming and uniform scaling give zero distance for both representations. Relayout preserves contacts but increases geometric D to 0.456, while unweighted D remains zero. Deleting one contact gives distances of 0.138 and 0.049 for unweighted and geometric D, respectively. The two descriptors therefore respond differently to spatial rearrangement and contact loss.

\clearpage
\begin{figure}[H]\centering\includegraphics[width=\textwidth]{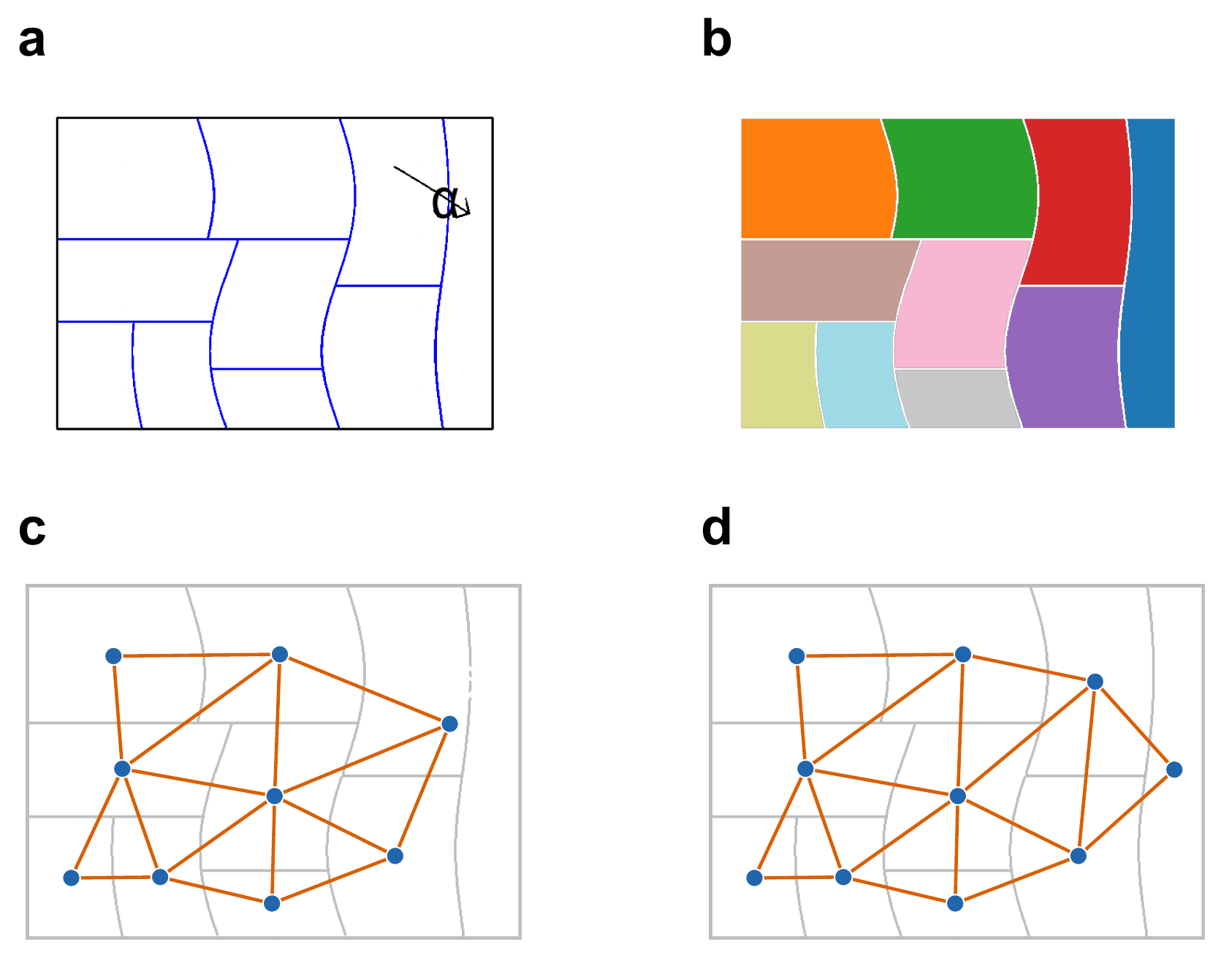}
\caption{Curved synthetic fixture with warp amplitude 24 pixels and seed 55. (a) Source image with interference. (b) Analytic partition. Extracted graphs (c) without repair and (d) with local repair.}\end{figure}

Without repair, this fixture yields nine regions instead of ten and contact F1 of 0.941. Local repair recovers ten regions and all reference contacts. Mean absolute distance error against the 23-diagram analytic gallery decreases from 0.0131 to 0.0072, and top-three overlap increases from one-third to one. The aggregate results across fixtures are shown in Figure S2.

\clearpage
\begin{figure}[H]\centering\includegraphics[width=\textwidth]{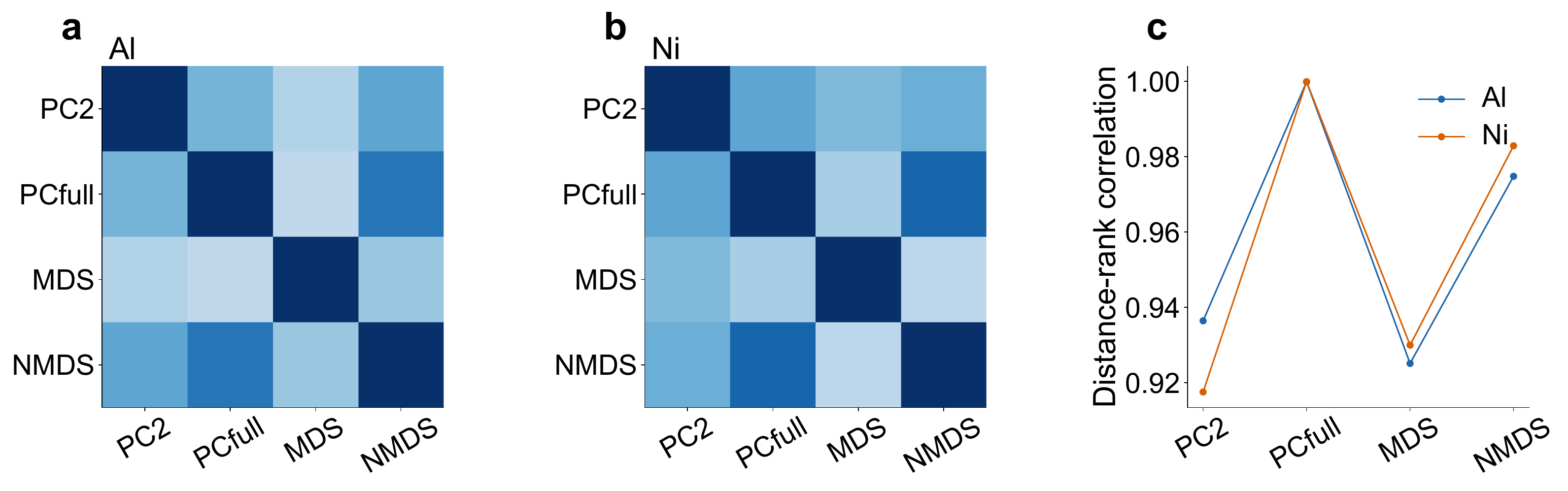}
\caption{Projection consistency for Al and Ni. (a,b) Cross-method partition ARI. PC2 and PCfull use two and all positive PCoA coordinates, and MDS and NMDS denote metric and nonmetric MDS. (c) Pair-distance rank correlation with the original geometric matrix.}\end{figure}

Ward partitions differ across embeddings. For Al, ARI between two-dimensional PCoA and metric MDS is 0.313, and between PCoA and nonmetric MDS is 0.537. Corresponding Ni values are 0.448 and 0.500. Figure S7 compares these partitions alongside pair-distance rank fidelity.

\clearpage
\begin{figure}[H]\centering\includegraphics[width=\textwidth,height=.70\textheight,keepaspectratio]{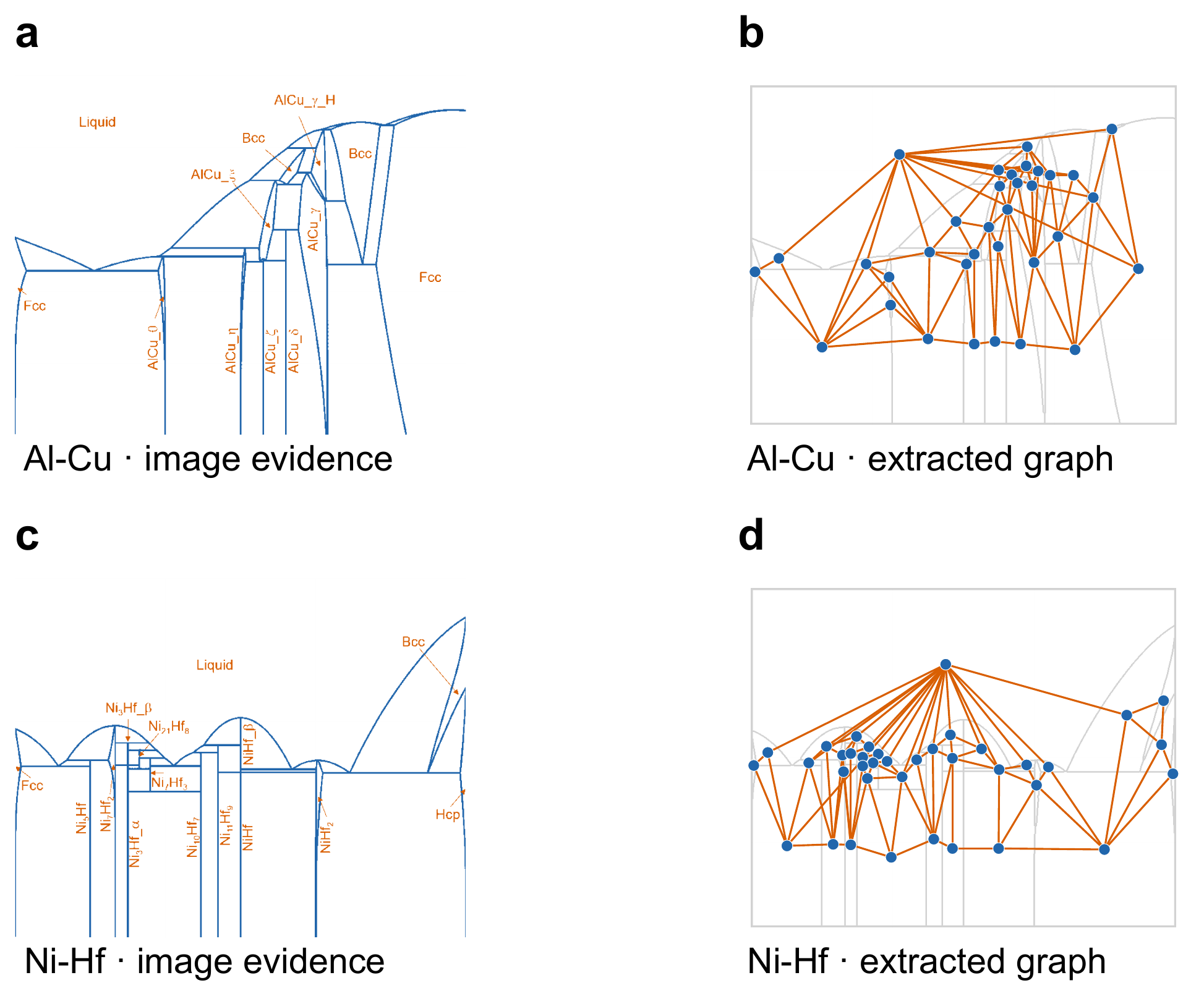}
\caption{Source-linked image evidence and extracted graphs. (a,b) Al--Cu. (c,d) Ni--Hf. Boundary evidence appears on the left and extracted node positions and contacts on the right.}\end{figure}

The Al--Cu and Ni--Hf examples place graph nodes inside extracted regions, with edges connecting regions that share a boundary. Node positions and contacts are derived from the source images. Disconnected regions remain distinct even when phase names coincide.

\clearpage
\begin{figure}[H]\centering\includegraphics[width=\textwidth]{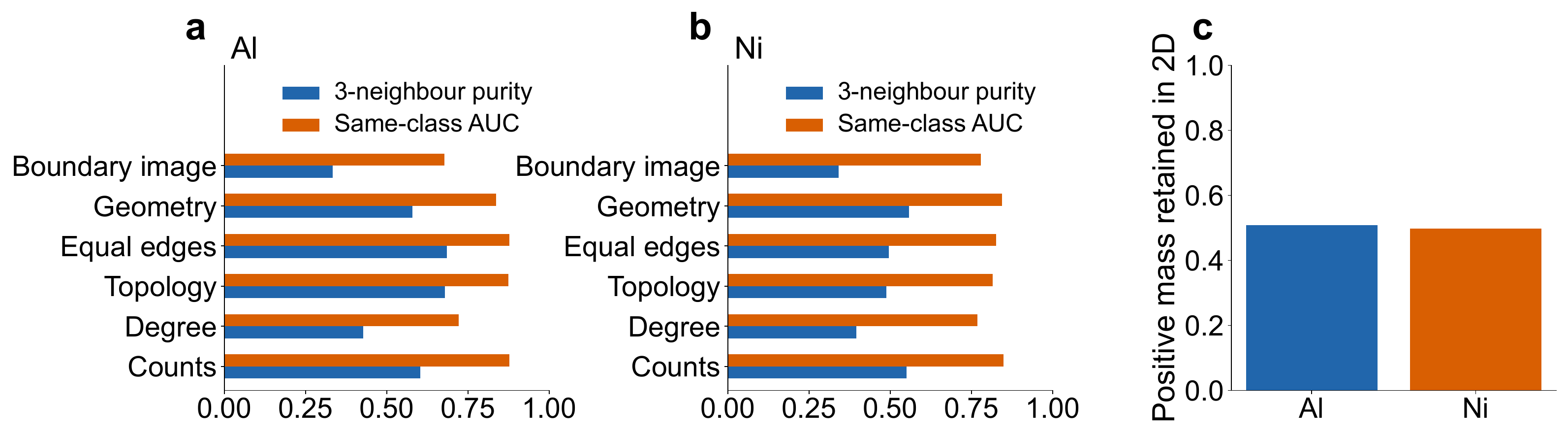}
\caption{Complementary comparison controls. (a,b) Three-neighbour purity and same-class pair AUC for Al and Ni. (c) Positive eigenvalue mass retained by two PCoA coordinates.}\end{figure}

Count features give same-class pair AUC of 0.877 for Al and 0.848 for Ni, compared with 0.837 and 0.844 for geometric D. Three-neighbour purity assesses local class agreement, pair AUC assesses same-class separation, and ARI compares complete partitions.




\clearpage
\section{Thermodynamic association and held-out sign prediction}
\label{sec:thermodynamic}

The pair reference is the Miedema-model mixing-enthalpy parameter table supplied with matminer. The table is attributed to Takeuchi and Inoue (2005). Each diagram is matched by its unordered element pair. Ni--Se is missing and is excluded from thermodynamic analyses, leaving 53 Al and 42 Ni records. The two representations of Al--Ni are counted once when a unique-pair aggregate is formed. Source records and analysis outputs are retained with the experiment files.

\begin{figure}[H]\centering
\includegraphics[width=\textwidth]{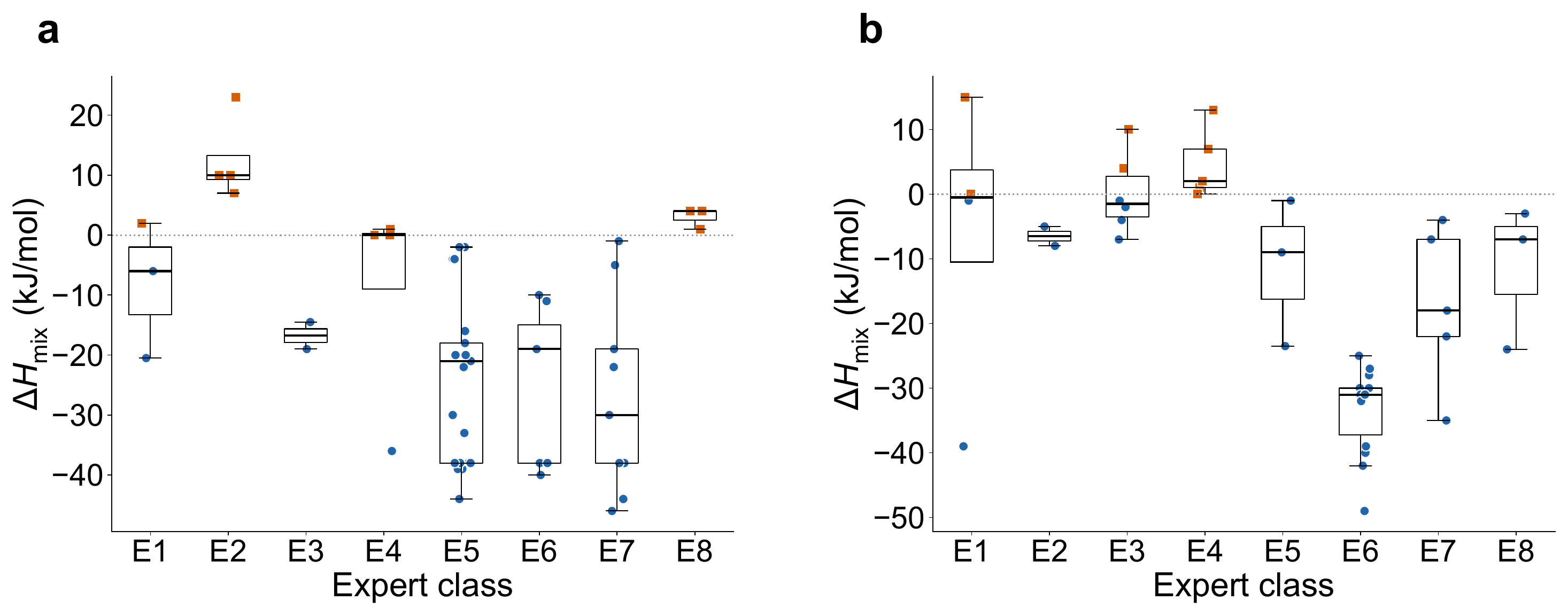}
\caption{Mixing enthalpy within the expert classes. (a,b) Al and Ni. Class identifiers E1--E8 retain the numbering used in the classification figures. Boxes show quartiles and medians; whiskers extend to the most extreme points within 1.5 interquartile ranges. Individual diagrams are shown with jitter, with orange squares for nonnegative and blue circles for negative enthalpy.}
\end{figure}

The rank-based between-class variance fraction is 0.465 for Al and 0.710 for Ni, with permutation $p=0.0001$ in both source analyses. These summaries describe association between expert classes and enthalpy. Expert memberships are held fixed during the comparisons.

\paragraph{Repeated holdouts and continuous regression.}
The five-diagram holdout experiment uses 200 random splits per collection and seed 20261109. Each split reserves five complete diagrams, giving 48 Al or 37 Ni training diagrams. Graph node counts are fixed descriptors; held-out enthalpies are excluded from fitting. The sign classifier selects its threshold by training balanced accuracy, while continuous regression fits enthalpy against $\log N$ by ordinary least squares. Across the 1000 held-out predictions per collection, sign accuracy is 0.902 for Al and 0.901 for Ni; pooled balanced accuracy is 0.935 and 0.912. Continuous RMSE is 14.17 and 12.06 kJ\,mol$^{-1}$. Repeated predictions are dependent because diagrams recur across splits. Figure~5d in the main text instead shows one prediction per diagram under leave-one-out regression. These predictions reproduce the supplied log-node-count regression errors; they do not convert sign accuracy into an RMSE.

%% file: references.bib
@book{Saunders_Miodownik_1998,
  editor = {Saunders, N. and Miodownik, A. P.},
  title = {{CALPHAD (Calculation of Phase Diagrams): A Comprehensive Guide}},
  publisher = {Pergamon},
  address = {Oxford},
  volume = {1},
  series = {Pergamon Materials Series},
  year = {1998},
  isbn = {9780080421292}
}

@article{feng2026machine,
  title={Machine learning insights into microstructural origins of transport and mechanical properties in porous microstructures},
  author={Feng, Longsheng and Wang, Bo and Chatterjee, Sourav and Heo, Tae Wook and Biener, Juergen},
  journal={Acta Materialia},
  pages={122092},
  year={2026},
  publisher={Elsevier}
}

@article{phase_classify,
  author = {Deffrennes, Guillaume and Terayama, Kei and Abe, Taichi and Tamura, Ryo},
  title = {{A machine learning--based classification approach for phase diagram prediction}},
  journal = {Materials \& Design},
  year = {2022},
  volume = {215},
  pages = {110497},
  doi = {10.1016/j.matdes.2022.110497}
}

@article{phase_ml,
  author = {Lund, J. and Wang, H. and Braatz, R. D. and Garc{\'{i}}a, R. E.},
  title = {{Machine learning of phase diagrams}},
  journal = {Materials Advances},
  year = {2022},
  volume = {3},
  number = {23},
  pages = {8485--8497},
  doi = {10.1039/d2ma00524g}
}

@article{phase_extract,
  author = {Dasgupta, Aparajita and Broderick, Scott R. and Mack, Connor and Kota, Bhargava U. and Subramanian, Ramachandran and Setlur, Srirangaraj and Govindaraju, Venu and Rajan, Krishna},
  title = {{Probabilistic Assessment of Glass Forming Ability Rules for Metallic Glasses Aided by Automated Analysis of Phase Diagrams}},
  journal = {Scientific Reports},
  year = {2019},
  volume = {9},
  number = {1},
  pages = {357},
  doi = {10.1038/s41598-018-36224-3}
}

@article{materials_features,
  author = {Ward, Logan and Agrawal, Ankit and Choudhary, Alok and Wolverton, Christopher},
  title = {{A general-purpose machine learning framework for predicting properties of inorganic materials}},
  journal = {npj Computational Materials},
  year = {2016},
  volume = {2},
  number = {1},
  pages = {16028},
  doi = {10.1038/npjcompumats.2016.28}
}

@article{matminer,
  author = {Ward, Logan and Dunn, Alexander and Faghaninia, Alireza and Zimmermann, Nils E.R. and Bajaj, Saurabh and Wang, Qi and Montoya, Joseph and Chen, Jiming and Bystrom, Kyle and Dylla, Maxwell and Chard, Kyle and Asta, Mark and Persson, Kristin A. and Snyder, G. Jeffrey and Foster, Ian and Jain, Anubhav},
  title = {{Matminer: An open source toolkit for materials data mining}},
  journal = {Computational Materials Science},
  year = {2018},
  volume = {152},
  pages = {60--69},
  doi = {10.1016/j.commatsci.2018.05.018}
}

@article{materials_project,
  author = {Jain, Anubhav and Ong, Shyue Ping and Hautier, Geoffroy and Chen, Wei and Richards, William Davidson and Dacek, Stephen and Cholia, Shreyas and Gunter, Dan and Skinner, David and Ceder, Gerbrand and Persson, Kristin A.},
  title = {{Commentary: The Materials Project: A materials genome approach to accelerating materials innovation}},
  journal = {APL Materials},
  year = {2013},
  volume = {1},
  number = {1},
  pages = {011002},
  doi = {10.1063/1.4812323}
}

@article{imagedata,
  author = {Mukaddem, Karim T. and Beard, Edward J. and Yildirim, Batuhan and Cole, Jacqueline M.},
  title = {{ImageDataExtractor: A Tool To Extract and Quantify Data from Microscopy Images}},
  journal = {Journal of Chemical Information and Modeling},
  year = {2020},
  volume = {60},
  number = {5},
  pages = {2492--2509},
  doi = {10.1021/acs.jcim.9b00734}
}

@article{chemdata,
  author = {Swain, Matthew C. and Cole, Jacqueline M.},
  title = {{ChemDataExtractor: A Toolkit for Automated Extraction of Chemical Information from the Scientific Literature}},
  journal = {Journal of Chemical Information and Modeling},
  year = {2016},
  volume = {56},
  number = {10},
  pages = {1894--1904},
  doi = {10.1021/acs.jcim.6b00207}
}

@article{dd_extraction,
  author = {Kumar, Rajan and Joshi, Ablokit and Khan, Salman A. and Misra, Shikhar},
  title = {{Automated extraction of synthesis parameters of pulsed laser-deposited materials from scientific literature}},
  journal = {Digital Discovery},
  year = {2024},
  volume = {3},
  number = {5},
  pages = {944--953},
  doi = {10.1039/d4dd00051j}
}

@article{dd_image,
  author = {Zheng, Zhiling and He, Zhiguo and Khattab, Omar and Rampal, Nakul and Zaharia, Matei A. and Borgs, Christian and Chayes, Jennifer T. and Yaghi, Omar M.},
  title = {{Image and data mining in reticular chemistry powered by GPT-4V}},
  journal = {Digital Discovery},
  year = {2024},
  volume = {3},
  number = {3},
  pages = {491--501},
  doi = {10.1039/d3dd00239j}
}

@article{dd_tetrahedron,
  author = {Hira, Kausik and Zaki, Mohd and Sheth, Dhruvil and Mausam and Krishnan, N. M. Anoop},
  title = {{Reconstructing the materials tetrahedron: challenges in materials information extraction}},
  journal = {Digital Discovery},
  year = {2024},
  volume = {3},
  number = {5},
  pages = {1021--1037},
  doi = {10.1039/d4dd00032c}
}

@article{molscribe,
  author = {Qian, Yujie and Guo, Jiang and Tu, Zhengkai and Li, Zhening and Coley, Connor W. and Barzilay, Regina},
  title = {{MolScribe: Robust Molecular Structure Recognition with Image-to-Graph Generation}},
  journal = {Journal of Chemical Information and Modeling},
  year = {2023},
  volume = {63},
  number = {7},
  pages = {1925--1934},
  doi = {10.1021/acs.jcim.2c01480}
}

@article{dd_provenance,
  author = {Statt, Michael J. and Rohr, Brian A. and Brown, Kris and Guevarra, Dan and Hummelsh{\o}j, Jens and Hung, Linda and Anapolsky, Abraham and Gregoire, John M. and Suram, Santosh K.},
  title = {{ESAMP: event-sourced architecture for materials provenance management and application to accelerated materials discovery}},
  journal = {Digital Discovery},
  year = {2023},
  volume = {2},
  number = {4},
  pages = {1078--1088},
  doi = {10.1039/d3dd00054k}
}

@article{region_graph,
  author = {Tremeau, A. and Colantoni, P.},
  title = {{Regions adjacency graph applied to color image segmentation}},
  journal = {IEEE Transactions on Image Processing},
  year = {2000},
  volume = {9},
  number = {4},
  pages = {735--744},
  doi = {10.1109/83.841950}
}

@article{morphology,
  author = {Haralick, Robert M. and Sternberg, Stanley R. and Zhuang, Xinhua},
  title = {{Image Analysis Using Mathematical Morphology}},
  journal = {IEEE Transactions on Pattern Analysis and Machine Intelligence},
  year = {1987},
  volume = {PAMI-9},
  number = {4},
  pages = {532--550},
  doi = {10.1109/tpami.1987.4767941}
}

@article{dd_metrics,
  author = {Borg, Christopher K. H. and Muckley, Eric S. and Nyby, Clara and Saal, James E. and Ward, Logan and Mehta, Apurva and Meredig, Bryce},
  title = {{Quantifying the performance of machine learning models in materials discovery}},
  journal = {Digital Discovery},
  year = {2023},
  volume = {2},
  number = {2},
  pages = {327--338},
  doi = {10.1039/d2dd00113f}
}

@article{graph_segmentation,
  author = {Felzenszwalb, Pedro F. and Huttenlocher, Daniel P.},
  title = {{Efficient Graph-Based Image Segmentation}},
  journal = {International Journal of Computer Vision},
  year = {2004},
  volume = {59},
  number = {2},
  pages = {167--181},
  doi = {10.1023/b:visi.0000022288.19776.77}
}

@article{normalized_cuts,
  author = {Jianbo Shi and Malik, J.},
  title = {{Normalized cuts and image segmentation}},
  journal = {IEEE Transactions on Pattern Analysis and Machine Intelligence},
  year = {2000},
  volume = {22},
  number = {8},
  pages = {888--905},
  doi = {10.1109/34.868688}
}

@article{thinning,
  author = {Zhang, T. Y. and Suen, C. Y.},
  title = {{A fast parallel algorithm for thinning digital patterns}},
  journal = {Communications of the ACM},
  year = {1984},
  volume = {27},
  number = {3},
  pages = {236--239},
  doi = {10.1145/357994.358023}
}

@article{contours,
  author = {Suzuki, Satoshi and Abe, Keiichi},
  title = {{Topological structural analysis of digitized binary images by border following}},
  journal = {Computer Vision, Graphics, and Image Processing},
  year = {1985},
  volume = {30},
  number = {1},
  pages = {32--46},
  doi = {10.1016/0734-189x(85)90016-7}
}

@article{portrait,
  author = {Bagrow, James P. and Bollt, Erik M.},
  title = {{An information-theoretic, all-scales approach to comparing networks}},
  journal = {Applied Network Science},
  year = {2019},
  volume = {4},
  number = {1},
  pages = {45},
  doi = {10.1007/s41109-019-0156-x}
}

@article{network_dynamics,
  author = {Donnat, Claire and Holmes, Susan},
  title = {{Tracking network dynamics: A survey using graph distances}},
  journal = {The Annals of Applied Statistics},
  year = {2018},
  volume = {12},
  number = {2},
  pages = {971--1012},
  doi = {10.1214/18-aoas1176}
}

@article{d_measure,
  author = {Schieber, Tiago A. and Carpi, Laura and D{\'{i}}az-Guilera, Albert and Pardalos, Panos M. and Masoller, Cristina and Ravetti, Mart{\'{i}}n G.},
  title = {{Quantification of network structural dissimilarities}},
  journal = {Nature Communications},
  year = {2017},
  volume = {8},
  number = {1},
  pages = {13928},
  doi = {10.1038/ncomms13928}
}

@article{graph_metrics,
  author = {Wills, Peter and Meyer, Fran{\c{c}}ois G.},
  title = {{Metrics for graph comparison: A practitioner's guide}},
  journal = {PLOS ONE},
  year = {2020},
  volume = {15},
  number = {2},
  pages = {e0228728},
  doi = {10.1371/journal.pone.0228728}
}

@article{pcoa,
  author = {Gower, J. C.},
  title = {{Some distance properties of latent root and vector methods used in multivariate analysis}},
  journal = {Biometrika},
  year = {1966},
  volume = {53},
  number = {3-4},
  pages = {325--338},
  doi = {10.1093/biomet/53.3-4.325}
}

@article{js_divergence,
  author = {Lin, J.},
  title = {{Divergence measures based on the Shannon entropy}},
  journal = {IEEE Transactions on Information Theory},
  year = {1991},
  volume = {37},
  number = {1},
  pages = {145--151},
  doi = {10.1109/18.61115}
}

@article{ward,
  author = {Ward, Joe H.},
  title = {{Hierarchical Grouping to Optimize an Objective Function}},
  journal = {Journal of the American Statistical Association},
  year = {1963},
  volume = {58},
  number = {301},
  pages = {236--244},
  doi = {10.1080/01621459.1963.10500845}
}

@article{ari,
  author = {Hubert, Lawrence and Arabie, Phipps},
  title = {{Comparing partitions}},
  journal = {Journal of Classification},
  year = {1985},
  volume = {2},
  number = {1},
  pages = {193--218},
  doi = {10.1007/bf01908075}
}

@article{silhouette,
  author = {Rousseeuw, Peter J.},
  title = {{Silhouettes: A graphical aid to the interpretation and validation of cluster analysis}},
  journal = {Journal of Computational and Applied Mathematics},
  year = {1987},
  volume = {20},
  pages = {53--65},
  doi = {10.1016/0377-0427(87)90125-7}
}

@article{bootstrap,
  author = {Efron, B.},
  title = {{Bootstrap Methods: Another Look at the Jackknife}},
  journal = {The Annals of Statistics},
  year = {1979},
  volume = {7},
  number = {1},
  pages = {1--26},
  doi = {10.1214/aos/1176344552}
}

@article{permutation_p,
  author = {Phipson, Belinda and Smyth, Gordon K},
  title = {{Permutation P-values Should Never Be Zero: Calculating Exact P-values When Permutations Are Randomly Drawn}},
  journal = {Statistical Applications in Genetics and Molecular Biology},
  year = {2010},
  volume = {9},
  number = {1},
  pages = {39},
  doi = {10.2202/1544-6115.1585}
}

@article{hungarian,
  author = {Kuhn, H. W.},
  title = {{The Hungarian method for the assignment problem}},
  journal = {Naval Research Logistics Quarterly},
  year = {1955},
  volume = {2},
  number = {1-2},
  pages = {83--97},
  doi = {10.1002/nav.3800020109}
}

@article{voc,
  author = {Everingham, Mark and Van Gool, Luc and Williams, Christopher K. I. and Winn, John and Zisserman, Andrew},
  title = {{The Pascal Visual Object Classes (VOC) Challenge}},
  journal = {International Journal of Computer Vision},
  year = {2010},
  volume = {88},
  number = {2},
  pages = {303--338},
  doi = {10.1007/s11263-009-0275-4}
}

@article{numpy,
  author = {Harris, Charles R. and Millman, K. Jarrod and van der Walt, St{\'{e}}fan J. and Gommers, Ralf and Virtanen, Pauli and Cournapeau, David and Wieser, Eric and Taylor, Julian and Berg, Sebastian and Smith, Nathaniel J. and Kern, Robert and Picus, Matti and Hoyer, Stephan and van Kerkwijk, Marten H. and Brett, Matthew and Haldane, Allan and del R{\'{i}}o, Jaime Fern{\'{a}}ndez and Wiebe, Mark and Peterson, Pearu and G{\'{e}}rard-Marchant, Pierre and Sheppard, Kevin and Reddy, Tyler and Weckesser, Warren and Abbasi, Hameer and Gohlke, Christoph and Oliphant, Travis E.},
  title = {{Array programming with NumPy}},
  journal = {Nature},
  year = {2020},
  volume = {585},
  number = {7825},
  pages = {357--362},
  doi = {10.1038/s41586-020-2649-2}
}

@article{scipy,
  author = {Virtanen, Pauli and Gommers, Ralf and Oliphant, Travis E. and Haberland, Matt and Reddy, Tyler and Cournapeau, David and Burovski, Evgeni and Peterson, Pearu and Weckesser, Warren and Bright, Jonathan and van der Walt, St{\'{e}}fan J. and Brett, Matthew and Wilson, Joshua and Millman, K. Jarrod and Mayorov, Nikolay and Nelson, Andrew R. J. and Jones, Eric and Kern, Robert and Larson, Eric and Carey, C J and Polat, {\.{I}}lhan and Feng, Yu and Moore, Eric W. and VanderPlas, Jake and Laxalde, Denis and Perktold, Josef and Cimrman, Robert and Henriksen, Ian and Quintero, E. A. and Harris, Charles R. and Archibald, Anne M. and Ribeiro, Ant{\^{o}}nio H. and Pedregosa, Fabian and van Mulbregt, Paul and {SciPy 1.0 Contributors} and Vijaykumar, Aditya and Bardelli, Alessandro Pietro and Rothberg, Alex and Hilboll, Andreas and Kloeckner, Andreas and Scopatz, Anthony and Lee, Antony and Rokem, Ariel and Woods, C. Nathan and Fulton, Chad and Masson, Charles and H{\"{a}}ggstr{\"{o}}m, Christian and Fitzgerald, Clark and Nicholson, David A. and Hagen, David R. and Pasechnik, Dmitrii V. and Olivetti, Emanuele and Martin, Eric and Wieser, Eric and Silva, Fabrice and Lenders, Felix and Wilhelm, Florian and Young, G. and Price, Gavin A. and Ingold, Gert-Ludwig and Allen, Gregory E. and Lee, Gregory R. and Audren, Herv{\'{e}} and Probst, Irvin and Dietrich, J{\"{o}}rg P. and Silterra, Jacob and Webber, James T and Slavi{\v{c}}, Janko and Nothman, Joel and Buchner, Johannes and Kulick, Johannes and Sch{\"{o}}nberger, Johannes L. and de Miranda Cardoso, Jos{\'{e}} Vin{\'{i}}cius and Reimer, Joscha and Harrington, Joseph and Rodr{\'{i}}guez, Juan Luis Cano and Nunez-Iglesias, Juan and Kuczynski, Justin and Tritz, Kevin and Thoma, Martin and Newville, Matthew and K{\"{u}}mmerer, Matthias and Bolingbroke, Maximilian and Tartre, Michael and Pak, Mikhail and Smith, Nathaniel J. and Nowaczyk, Nikolai and Shebanov, Nikolay and Pavlyk, Oleksandr and Brodtkorb, Per A. and Lee, Perry and McGibbon, Robert T. and Feldbauer, Roman and Lewis, Sam and Tygier, Sam and Sievert, Scott and Vigna, Sebastiano and Peterson, Stefan and More, Surhud and Pudlik, Tadeusz and Oshima, Takuya and Pingel, Thomas J. and Robitaille, Thomas P. and Spura, Thomas and Jones, Thouis R. and Cera, Tim and Leslie, Tim and Zito, Tiziano and Krauss, Tom and Upadhyay, Utkarsh and Halchenko, Yaroslav O. and V{\'{a}}zquez-Baeza, Yoshiki},
  title = {{SciPy 1.0: fundamental algorithms for scientific computing in Python}},
  journal = {Nature Methods},
  year = {2020},
  volume = {17},
  number = {3},
  pages = {261--272},
  doi = {10.1038/s41592-019-0686-2}
}

@article{networkx,
  author = {Hagberg, Aric A. and Schult, Daniel A. and Swart, Pieter J.},
  title = {{Exploring Network Structure, Dynamics, and Function using NetworkX}},
  journal = {Proceedings of the Python in Science Conference},
  year = {2008},
  pages = {11--15},
  doi = {10.25080/tcwv9851}
}

@article{matplotlib,
  author = {Hunter, John D.},
  title = {{Matplotlib: A 2D Graphics Environment}},
  journal = {Computing in Science \& Engineering},
  year = {2007},
  volume = {9},
  number = {3},
  pages = {90--95},
  doi = {10.1109/mcse.2007.55}
}

@article{fair,
  author = {Wilkinson, Mark D. and Dumontier, Michel and Aalbersberg, IJsbrand Jan and Appleton, Gabrielle and Axton, Myles and Baak, Arie and Blomberg, Niklas and Boiten, Jan-Willem and da Silva Santos, Luiz Bonino and Bourne, Philip E. and Bouwman, Jildau and Brookes, Anthony J. and Clark, Tim and Crosas, Merc{\`{e}} and Dillo, Ingrid and Dumon, Olivier and Edmunds, Scott and Evelo, Chris T. and Finkers, Richard and Gonzalez-Beltran, Alejandra and Gray, Alasdair J.G. and Groth, Paul and Goble, Carole and Grethe, Jeffrey S. and Heringa, Jaap and 't Hoen, Peter A.C and Hooft, Rob and Kuhn, Tobias and Kok, Ruben and Kok, Joost and Lusher, Scott J. and Martone, Maryann E. and Mons, Albert and Packer, Abel L. and Persson, Bengt and Rocca-Serra, Philippe and Roos, Marco and van Schaik, Rene and Sansone, Susanna-Assunta and Schultes, Erik and Sengstag, Thierry and Slater, Ted and Strawn, George and Swertz, Morris A. and Thompson, Mark and van der Lei, Johan and van Mulligen, Erik and Velterop, Jan and Waagmeester, Andra and Wittenburg, Peter and Wolstencroft, Katherine and Zhao, Jun and Mons, Barend},
  title = {{The FAIR Guiding Principles for scientific data management and stewardship}},
  journal = {Scientific Data},
  year = {2016},
  volume = {3},
  number = {1},
  pages = {160018},
  doi = {10.1038/sdata.2016.18}
}

@article{cgcnn,
  author = {Xie, Tian and Grossman, Jeffrey C.},
  title = {{Crystal Graph Convolutional Neural Networks for an Accurate and Interpretable Prediction of Material Properties}},
  journal = {Physical Review Letters},
  year = {2018},
  volume = {120},
  number = {14},
  pages = {145301},
  doi = {10.1103/physrevlett.120.145301}
}

@article{matbench,
  author = {Dunn, Alexander and Wang, Qi and Ganose, Alex and Dopp, Daniel and Jain, Anubhav},
  title = {{Benchmarking materials property prediction methods: the Matbench test set and Automatminer reference algorithm}},
  journal = {npj Computational Materials},
  year = {2020},
  volume = {6},
  number = {1},
  pages = {138},
  doi = {10.1038/s41524-020-00406-3}
}

@article{centrality,
  author = {Bonacich, Phillip and Lloyd, Paulette},
  title = {{Eigenvector-like measures of centrality for asymmetric relations}},
  journal = {Social Networks},
  year = {2001},
  volume = {23},
  number = {3},
  pages = {191--201},
  doi = {10.1016/s0378-8733(01)00038-7}
}

@article{nmi,
  author = {Vinh, Nguyen Xuan and Epps, Julien and Bailey, James},
  title = {{Information Theoretic Measures for Clusterings Comparison: Variants, Properties, Normalization and Correction for Chance}},
  journal = {Journal of Machine Learning Research},
  year = {2010},
  volume = {11},
  pages = {2837--2854},
  url = {https://jmlr.org/papers/v11/vinh10a.html}
}

@article{sklearn,
  author = {Pedregosa, Fabian and Varoquaux, Ga{\"{e}}l and Gramfort, Alexandre and Michel, Vincent and Thirion, Bertrand and Grisel, Olivier and Blondel, Mathieu and Prettenhofer, Peter and Weiss, Ron and Dubourg, Vincent and Vanderplas, Jake and Passos, Alexandre and Cournapeau, David and Brucher, Matthieu and Perrot, Matthieu and Duchesnay, {\'{E}}douard},
  title = {{Scikit-learn: Machine Learning in Python}},
  journal = {Journal of Machine Learning Research},
  year = {2011},
  volume = {12},
  pages = {2825--2830},
  url = {https://jmlr.org/papers/v12/pedregosa11a.html}
}

@misc{computherm,
 author = {{CompuTherm LLC}},
 title = {Phase Diagrams},
 howpublished = {\url{https://computherm.com/phase_diagrams}},
 note = {Accessed 15 October 2026}
}

@InProceedings{diagram_topology,
author = {Potts, Catherine and Yang, Liping and Oyen, Diane and Wohlberg, Brendt},
title = {A Topological Graph-Based Representation for Denoising Low Quality Binary Images},
booktitle = {Proceedings of the IEEE/CVF International Conference on Computer Vision (ICCV) Workshops},
month = {Oct},
year = {2019},
doi = {10.1109/ICCVW.2019.00222},
pages = {1788--1798}
}

@inproceedings{automated_phase_analysis,
  author = {Kota, Bhargava Urala and Nair, Rathin Radhakrishnan and Setlur, Srirangaraj and Dasgupta, Aparajita and Broderick, Scott R. and Govindaraju, Venu and Rajan, Krishna},
  title = {Automated Analysis of Phase Diagrams},
  booktitle = {2017 14th IAPR International Conference on Document Analysis and Recognition (ICDAR)},
  year = {2017},
  volume = {2},
  pages = {17--18},
  publisher = {IEEE},
  doi = {10.1109/ICDAR.2017.256}
}

@article{phase_graph_history,
  author = {Kosyakov, Viktor and Shestakov, Vladimir and Grachev, Eugeny},
  title = {Phase Diagram Triangulation: Topology, Classification, Enumeration, Experiment Planning},
  journal = {MATCH Communications in Mathematical and in Computer Chemistry},
  year = {2013},
  volume = {69},
  pages = {795--804},
  url = {https://match.pmf.kg.ac.rs/electronic_versions/Match69/n3/match69n3_795-804.pdf}
}

@article{kruskal_mds,
  author = {Kruskal, Joseph B.},
  title = {{Multidimensional scaling by optimizing goodness of fit to a nonmetric hypothesis}},
  journal = {Psychometrika},
  year = {1964},
  volume = {29},
  pages = {1--27},
  doi = {10.1007/BF02289565}
}

@article{li2026fluid,
  author    = {Li, Yuanhao},
  title     = {Fluid density regulation under nanoconfinement revealed by machine learning},
  journal   = {Physical Chemistry Chemical Physics},
  year      = {2026},
  volume    = {28},
  number    = {10},
  pages     = {6200--6207},
  doi       = {10.1039/d5cp03804a}
}

@misc{li2025element2vecbuildchemicalelement,
      title={Element2Vec: Build Chemical Element Representation from Text for Property Prediction}, 
      author={Yuanhao Li and Keyuan Lai and Tianqi Wang and Qihao Liu and Jiawei Ma and Yuan-Chao Hu},
      year={2025},
      eprint={2510.13916},
      archivePrefix={arXiv},
      primaryClass={cs.CL},
      url={https://arxiv.org/abs/2510.13916}, 
}

@article{tu2026active,
  author    = {Tu, Zhengyu and Dong, Guanchen and Chen, Yuxuan and Li, Qing-an and Li, Xiaotong and Zhang, Shan and Li, Jian and Li, Yuanhao and Guan, Pengfei},
  title     = {Active learning-driven global search for neutral gold clusters via neural network potential},
  journal   = {Physical Chemistry Chemical Physics},
  year      = {2026},
  volume    = {28},
  number    = {27},
  pages     = {17114--17121},
  doi       = {10.1039/d6cp01444e}
}

@article{takeuchi2010mixing,
  author    = {Takeuchi, A. and Inoue, A.},
  title     = {Mixing enthalpy of liquid phase calculated by miedema’s scheme and approximated with sub-regular solution model for assessing forming ability of amorphous and glassy alloys},
  journal   = {Intermetallics},
  year      = {2010},
  volume    = {18},
  number    = {9},
  pages     = {1779--1789},
  doi       = {10.1016/j.intermet.2010.06.003}
}

@article{meng2025negative,
  author    = {Meng, Jiaqi and Chen, Xuefei and An, Zibing and Liu, Yi and Zhao, Yonghao and Zhou, Hao and Han, Xiaodong},
  title     = {Negative mixing enthalpy approach for advanced multi-component alloys: a perspective for high strength yet ductile alloy development},
  journal   = {Materials Research Letters},
  year      = {2025},
  volume    = {13},
  number    = {9},
  pages     = {903--916},
  doi       = {10.1080/21663831.2025.2533947}
}

@article{chen2023map,
  author    = {Chen, Wei and Hilhorst, Antoine and Bokas, Georgios and Gorsse, Stéphane and Jacques, Pascal J. and Hautier, Geoffroy},
  title     = {A map of single-phase high-entropy alloys},
  journal   = {Nature Communications},
  year      = {2023},
  volume    = {14},
  number    = {1},
  pages     = {2856},
  doi       = {10.1038/s41467-023-38423-7}
}

@article{takeuchi2005,
 author={Takeuchi, Akira and Inoue, Akihisa},
 title={Classification of Bulk Metallic Glasses by Atomic Size Difference, Heat of Mixing and Period of Constituent Elements and Its Application to Characterization of the Main Alloying Element},
 journal={Materials Transactions}, year={2005}, volume={46}, number={12}, pages={2817--2829}, doi={10.2320/matertrans.46.2817}
}

@article{ouyang2025graph,
  title={Graph learning metallic glass discovery from Wikipedia},
  author={Ouyang, Kaichen and Zhang, Shiyun and Liu, Song-Ling and Tian, Jiachuan and Li, Yuanhao and Tong, Hua and Bai, Hai-Yang and Wang, Wei-Hua and Hu, Yuan-Chao},
  journal={AI for Science},
  volume={1},
  number={2},
  pages={025004},
  year={2025},
  publisher={IOP Publishing}
}

@article{schwalbe2019graph,
  title={Graph similarity drives zeolite diffusionless transformations and intergrowth},
  author={Schwalbe-Koda, Daniel and Jensen, Zach and Olivetti, Elsa and G{\'o}mez-Bombarelli, Rafael},
  journal={Nature materials},
  volume={18},
  number={11},
  pages={1177--1181},
  year={2019},
  publisher={Nature Publishing Group UK, London}
}
